\documentclass[12pt]{article}
\usepackage{amsmath}
\usepackage{amssymb}
\usepackage{amsthm}
\usepackage{mathtools,bm}
\usepackage{booktabs}
\usepackage{array}
\usepackage[titletoc,title]{appendix}
\usepackage{graphicx}
\usepackage{float}
\usepackage{wrapfig}
\numberwithin{equation}{section}
\usepackage[left=0.81in,right=0.81in,top=0.81in,bottom=0.85in]{geometry}
\usepackage{setspace}
\PassOptionsToPackage{hyphens}{url}
\usepackage[linktocpage]{hyperref}
\usepackage{xurl}   
\newtheorem{theorem}{Theorem}[section]
\newtheorem{lemma}[theorem]{Lemma}
\newtheorem{proposition}[theorem]{Proposition}
\newtheorem{corollary}[theorem]{Corollary}
\theoremstyle{remark}
\newtheorem{remark}[theorem]{Remark}

\newcommand{\dd}{\,\mathrm{d}}
\newcommand{\phif}{\phi_f}

\newcommand{\Hf}{H_f}

\newcommand{\Bmon}{\mathcal B_{\rm mon}}
\newcommand{\Bcoth}{\mathcal B_{\coth}}
\newcommand{\Ccal}{\mathcal C_f}
\newcommand{\AdS}{\mathrm{AdS}}

\hypersetup{pdftitle={Explicit Necessary Conditions for Regular O(4) Bounces in Asymptotically AdS4 Gravity, with Certified Applications},pdfauthor={M. Naghdi}}

\begin{document}
\title{\bf Explicit Necessary Conditions for Regular $O(4)$ Bounces in Asymptotically AdS$_4$ Gravity, \\ with Certified Applications}
\author{{\bf M. Naghdi \footnote{E-Mail: m.naghdi@ilam.ac.ir} } \\
\textit{Department of Physics, Faculty of Basic Sciences}, \\
\textit{University of Ilam, Ilam, West of Iran.}}

\date{\today}

\maketitle

\enlargethispage{0.1cm}
\thispagestyle{empty}
\vspace{-0.5cm}

\begin{center}
\textbf{Abstract}
\end{center}
We derive explicit, potential-only necessary conditions for regular, nonconstant, $O(4)$-symmetric Euclidean solutions of four-dimensional Einstein gravity coupled to a single scalar field, with an asymptotically anti-de Sitter (AdS) end at a scalar-potential extremum, which may be either a minimum or a maximum. The barrier cost between the center value
and the asymptotic extremum, an integral of the potential alone, must be smaller than twice the difference of the AdS expansion rates at those two field values. Building on the known radial energy-dissipation inequality, we obtain a field-space formulation that requires no monotonicity assumption on the scalar profile; in the thin-wall limit, it reduces to the Coleman--de Luccia quenching condition. We strengthen this obstruction by retaining the dissipation still to come, deriving a self-consistent potential-only bound and a sharper one-sided last-passage criterion, and we develop first-passage weighted tests, including a $\coth$-weighted one.
Exact-rational and interval-arithmetic certificates for quartic, sextic and degree-twelve examples, including over the rounding boxes of the source tables, delimit their reach. A quartic reference potential is excluded, its certified barrier cost exceeding the gravitational allowance by a factor of $11.6$, and independently by a degree-26 inequality-form fake-superpotential certificate. For a quartic benchmark family, exact-rational certificates establish all-center non-existence at nine discrete barrier curvatures between $112.33$ and $200$ and throughout the continuous band $118.0261$--$118.1$. We also obtain explicit sufficient field-rescaling bounds for all admissible centers in fourteen bounded-below sextic examples. A real function satisfying the fake-superpotential inequality gives a separate sufficient non-existence criterion; our integral tests are necessary and do not establish the proposed converse. The published sextic and degree-twelve examples pass the relevant conditions, as they must if the reported bounces exist; passing does not prove existence. A negative-control calibration and double-precision threshold estimates are reported separately and are not rigorous brackets.

\vspace{0.3cm}

\newpage
\setlength{\topmargin}{-0.7in}


\section{Introduction}\label{sec:intro}
The existence of Euclidean bounce solutions is a central question in semiclassical vacuum decay, following the classic constructions of Coleman and Coleman--de Luccia (CdL) \cite{Coleman1977, CDL1980}. For a recent review of the semiclassical formalism and its gravitational extensions, see \cite{Devoto2022}. In a gravitational theory whose Euclidean solution approaches an asymptotically anti-de Sitter (AdS) extremum of the scalar potential, the radial friction term tends to a nonzero constant rather than vanishing at large
radius. Consequently, the familiar flat-space overshoot/undershoot intuition does not, by itself, settle whether a regular bounce exists. It is therefore useful to develop criteria that can exclude bounces directly from the scalar potential, without relying on numerical shooting scans and, where possible, with rigorous certificates. We give such criteria here, together with exact-rational and interval certificates for specific potentials. For the quartic reference potential, the resulting necessary condition is violated by a factor of $11.6$, which excludes every regular nonconstant $O(4)$ bounce for that model; for the Wong quartic benchmark \cite{Existence2017}, we certify all-center exclusion at nine fixed barrier curvatures and throughout a continuous parameter interval.

\paragraph{Known results:}
The criteria developed in this paper build on several established results. We summarize the relevant literature first, both to place our analysis in context and to distinguish the results used here from the contributions made below.

\begin{itemize}
\item \emph{Energy dissipation.}
Masoumi, Paban and Weinberg \cite{MPW2017} showed that every $O(4)$ bounce with a Minkowski or AdS false vacuum satisfies
\begin{equation}\label{eq:mpw-bound}
\int_0^\infty \phi'^2\,\dd\xi
<
\frac{2}{\sqrt{3\kappa}}
\left(\sqrt{|U_{\rm tv}|}-\sqrt{|U_{\rm fv}|}\right),
\end{equation}
their gradient bound, where $\kappa=8\pi G$, $U_{\rm tv}$ and $U_{\rm fv}$ are their true- and false-vacuum energies, $\xi$ is the Euclidean radius and primes denote $d/d\xi$. Evaluated at the actual center value $\phi_0$ in place of the true vacuum, the same
argument gives the inequality $\int_0^\infty\phi'^2\dd\xi<2(H_0-H_f)$ of equation \eqref{eq:uppergrad} below, where $H=\sqrt{-V/3}$ is the local AdS rate and $H_0$, $H_f$ are its values at the center $\phi_0$ and at the asymptotic extremum $\phi_f$. They showed that this bound encompasses the thin-wall (TW) bound and its strong-gravity generalization as limiting cases, and noted that an AdS vacuum can be a local maximum provided it respects the Breitenlohner--Freedman (BF) bound~\cite{BreitenlohnerFreedman1982}. Our starting point is this energy-dissipation inequality; the main step here is to turn it into lower bounds on the same integral expressed directly in terms of the scalar potential, without assuming that the scalar profile is monotone.

\item \emph{Thin-wall quenching.}
The gravitational stabilization condition
\begin{equation} \label{eq:tw-quench}
\epsilon\le
\frac34\kappa S_1^2+\sqrt{-3\kappa V_f}\,S_1 ,
\end{equation}
with $\epsilon$ the vacuum-energy splitting and $S_1$ the wall tension, was obtained in the TW analysis of CdL \cite{CDL1980} and Parke \cite{Parke1983}, and in the construction of Abbott and Park (AP) \cite{AbbottPark1985}, whose equation (10) follows from Boucher's method without imposing the TW approximation. Corollary~\ref{cor:cdl} shows that our condition reduces to this known quenching bound in the appropriate limit. The TW result is thus recovered as a limiting case rather than claimed as a new result.

\item \emph{Fake superpotential.}
Boucher \cite{Boucher1984} showed that the existence of a real function $f_{\rm B}$ satisfying
\begin{equation} \label{eq:boucher-ineq}
f_{\rm B}(\phi_f)=\sqrt{-V(\phi_f)/(3\kappa)},
\qquad
2f_{\rm B}'^2-3\kappa f_{\rm B}^2\le V
\end{equation}
implies a positive-energy theorem and hence stability. His discussion stresses that the inequality form is allowed and that the method can prove stability but never instability. Park and Abbott (PA) \cite{ParkAbbott1986} proposed a converse interpretation: failure of the condition at a point $\phi_s$ with $f_{\rm B}'(\phi_s)=0 \neq V'(\phi_s)$ was argued to mark the starting point of a bounce. Their argument neglects the $1/\rho^2$ term, with $\rho$ the areal radius, assumes a monotone scalar profile and then removes the approximation by a potential-comparison step; at that level of rigor the criterion is sharp. The validity of this converse is not established here: our integral criteria are independent necessary conditions and do not imply that failure of the fake-superpotential condition guarantees the existence of a bounce. Espinosa \cite{Espinosa2019, Espinosa2020} reformulated the construction in terms of the existence of a critical tunneling potential (Remark \ref{rem:espinosa}). Engelhardt and Nally \cite{WeakFake2026} call the inequality form a ``weak fake superpotential'' and prove that it implies a positive-mass theorem and the AdS Penrose inequality for standard boundary conditions, and hence that no CdL bubble exists. This is a \emph{sufficient} condition for non-existence when the required function exists on the relevant field-space domain and the stated boundary conditions apply. It is logically distinct from the necessary integral tests developed here; no converse is assumed.

\item \emph{Qualitative and numerical existence results.}
Ghosh et al. (Ghosh) \cite{Ghosh2021} used the mechanical analogue to show that a bounce cannot end exactly at an extremum and must start at a point satisfying $-V(\phi_0)>-V(\phi_f)$; these statements correspond to our Lemmas~\ref{lem:center} and~\ref{lem:ordering}. They also argued that friction can make an undershoot unavoidable and derived a sufficient condition for existence. Wong et al. (Wong) \cite{Existence2017} numerically mapped the existence window as a function of the barrier-curvature parameter $\beta$ in a quartic potential family; this benchmark is revisited in Section~\ref{sec:benchmark}. Searches for CdL bubbles in explicit AdS compactifications have been carried out in \cite{Dibitetto2023}. The criteria developed here are complementary to such searches: they can exclude a specified potential without a parameter scan.

\item \emph{De Sitter.}
For compact de Sitter (dS) instantons, potential-based conditions have been obtained by comparing $-V''$ with $4H^2$. This question was studied in a fixed-background approximation in \cite{JensenSteinhardt1984}. A condition guaranteeing that an instanton crosses the barrier at least once, together with a necessary condition at \emph{some} point of the barrier, was derived in \cite{BalekDemetrian2004}. The corresponding problem on a fixed dS background was considered in \cite{Vicentini2022}, while \cite{HackworthWeinberg2005} showed that the local condition is not universal. These arguments rely on the compact dS geometry, in which the scale factor returns to zero and do not directly extend to non-compact AdS bounces. To our knowledge, no analogous sufficient-existence condition is available for the latter setting.

\item \emph{Different objects.}
Several related works address quantities or solutions distinct from the existence criteria considered here. Among them, lower bounds on the bounce action in flat space were derived in \cite{SatoTakimoto2017}, while pseudo-bounce actions in the presence of gravity were studied in \cite{MirbabayiVillado2025}. Flat-space instantons for potentials unbounded below, a setting related to the unbounded sextic cases discussed in Remark~\ref{rem:Cf}, were treated in \cite{MukhanovSorin2021}. The gravitationally dominated regime, and its extension to dS, AdS and Minkowski backgrounds, is analysed in \cite{Mukhanov2024}.

\end{itemize}

\paragraph{What this paper adds:}
We do not claim the energy-dissipation inequality, its TW limit or the fake-superpotential criterion as new results. Our contributions are instead the following:
\begin{enumerate}
\item We derive a field-space lower bound on $\int_0^\infty\phi'^2\dd\xi$ that is valid without assuming monotonicity of the scalar profile. Combined with the radial energy-dissipation inequality, it yields a potential-only test expressed in terms of $V$, the center value and the asymptotic extremum. We also identify the admissible-center set $\Ccal$ and show that violation of the resulting necessary condition at every admissible center excludes regular bounces (Theorem~\ref{thm:general}).
    
\item We derive an explicit, non-monotone, self-consistent integral test (Theorem~\ref{thm:general-selfconsistent}), certified for all 16 sextic examples considered here. We further obtain a stronger one-sided last-passage refinement, expressed through the minimal last-passage functional $T_*$ (Theorem~\ref{thm:selfcons}), together with exact-rational field-rescaling quenching factors for the 14 bounded-below sextic samples. For the Wong quartic benchmark, we provide fixed-parameter certificates for the $T_*$ refinement, and exact-rational endpoint and monotonicity certificates establishing all-center non-existence throughout the continuous interval $118.0261\le\beta\le118.1$. This certified interval lies above the numerically inferred Boucher-branch breakdown threshold, which is reported separately as a double-precision diagnostic and is not used in the non-existence proof (Section~\ref{sec:benchmark}).
    
\item We develop first-passage weighted tests, including a $\coth$-weighted criterion, that incorporate additional information from the radial friction term (Section~\ref{sec:weighted}).
    
\item We provide exact-rational and interval-arithmetic certificates for specific potentials: the quartic reference potential, the 16 sextic examples and the four degree-twelve examples of Ghosh \cite{Ghosh2021}. These include a certificate covering the
rounding boxes of the source table (Sections~\ref{sec:quartic}--\ref{sec:degree12}).

\item We establish the scope of the results with respect to the asymptotic AdS boundary behavior. The conditions require only convergence to the asymptotic extremum and therefore apply to any admissible falloff satisfying the assumptions stated in the theorems. This is relevant in particular for scalar masses in the window $-9/4<m^2L^2<-5/4$, with $L_f$ the AdS radius, where the theorem of \cite{WeakFake2026} requires separate care (Table \ref{tab:BF}).
    
\end{enumerate}
\paragraph{Logical status:}
The basic criterion is a theorem for the stated class of solutions. The quartic application and the certified Wong parameter interval establish non-existence for the specified potentials and parameter values. By contrast, the sextic and degree-twelve
applications are consistency tests on examples for which regular bounces have been reported: satisfying a necessary condition does not establish the existence of a bounce. The weighted criteria require the potential derivative to have a definite sign on the
field interval between the center and the asymptotic extremum. Together with the field equation, this assumption yields monotonicity on the first-passage segment only; no monotonicity of the full scalar profile is required. Numerical comparisons, including shooting calculations and parameter scans for the benchmark of Section~\ref{sec:benchmark}, are performed in double precision and are presented as diagnostics rather than rigorous existence or non-existence proofs. Finally, the $O(4)$ symmetry of the bounce is assumed throughout and is not derived (see Section \ref{sec:discussion}).

\paragraph{Organization of the paper:}
Section \ref{sec:setup} fixes the field equations, the asymptotic assumptions and the scalar falloff classification. Section \ref{sec:general} proves the general potential-only obstruction and its self-consistent strengthenings.
Sections \ref{sec:quartic} and \ref{sec:sextic} apply the tests to the quartic reference potential and the sextic families. Section \ref{sec:weighted} develops the first-passage weighted tests; Section \ref{sec:degree12} treats the degree-twelve examples and their exact certificates; and Section~\ref{sec:benchmark} compares the tests with the Wong numerical existence window. Section \ref{sec:general2} sketches generalizations, while Section \ref{sec:discussion} states the limitations and Section \ref{sec:conclusion} concludes and describes the computational archive.

\section{Field equations and asymptotic assumptions} \label{sec:setup}
We work in four Euclidean dimensions with $\kappa=1$ and action
\begin{equation}
S_E=\int\dd^4x\sqrt g\left[-\frac12R+\frac12(\nabla\phi)^2+V(\phi)\right].
\label{eq:action}
\end{equation}
Here $(\nabla\phi)^2=g^{\mu\nu}\partial_\mu\phi\,\partial_\nu\phi$, and the Riemann tensor is normalised so that a round sphere has $R>0$ and AdS has $R<0$. We are interested in nonconstant solutions; the constant configuration at the asymptotic extremum is not a bounce. For an $O(4)$-invariant configuration,
\begin{equation}
\dd s^2=\dd\xi^2+\rho(\xi)^2\dd\Omega_3^2,
\label{eq:metric}
\end{equation}
where $\xi$ is the Euclidean radius, $\rho$ the areal radius of the $S^3$ orbits and $\dd\Omega_3^2$ the unit three-sphere metric, the scalar equation and Einstein equations reduce to 
\begin{align}
\phi''+3\frac{\rho'}{\rho}\phi'&=V'(\phi),
\label{eq:scalar}\\
\rho'^2&=1+\frac{\rho^2}{3}\left(\frac12\phi'^2-V\right),
\label{eq:constraint}\\
\rho''&=-\frac{\rho}{3}(\phi'^2+V).
\label{eq:rhoeq}
\end{align}
Only two of these are independent: the residual of \eqref{eq:constraint} has vanishing derivative along the flow of \eqref{eq:scalar} and \eqref{eq:rhoeq} and it vanishes at the regular center. A regular center at $\xi=0$ obeys
\begin{equation}
\rho(0)=0,\qquad
\rho'(0)=1,\qquad
\phi(0)=\phi_0,\qquad
\phi'(0)=0.
\label{eq:center}
\end{equation}
By a regular classical center, we mean the usual smooth $O(4)$-invariant extension through $\xi=0$. In particular, the field and metric have the local expansions
\begin{equation}
\rho(\xi)=\xi+O(\xi^3),\qquad
\phi(\xi)=\phi_0+\frac{V'(\phi_0)}{8}\xi^2+o(\xi^2)
\quad(\xi\downarrow0).
\label{eq:centerexpansion}
\end{equation}
These expansions follow from smooth $O(4)$ invariance: $\rho$ has an odd expansion and $\phi$ an even expansion about the center, with their leading coefficients fixed by equations \eqref{eq:scalar}--\eqref{eq:rhoeq}. We assume that $V\in C^2$, that the solution is classical, that $\rho(\xi)>0$ for all $\xi>0$ and that there is an asymptotically AdS end at an extremum $\phif$. We do not assume that this extremum is a local minimum: an AdS maximum is also allowed, provided the stated asymptotic boundary condition is satisfied. We refer to it throughout as the asymptotic AdS extremum, without identifying a maximum with a conventional metastable false vacuum. The asymptotic conditions are \footnote{No monotonicity assumption is imposed in the general results of Sections~\ref{sec:general}--\ref{sec:quartic}. The combinations $f$, $E$ and $H$ introduced in equations \eqref{eq:defs}--\eqref{eq:Hprime} at the end of this section are the basic tools of the proofs; the discussion of falloffs in subsection \ref{subsec:BF} is self-contained and is not used by them.}
\begin{equation}
\phi(\xi)\longrightarrow\phif,\qquad
V'(\phif)=0,\qquad
V_f:=V(\phif)<0,\qquad
\frac{\rho'}{\rho}\longrightarrow
\Hf:=\sqrt{-V_f/3}>0.
\label{eq:asymptotic}
\end{equation}

\subsection{Scalar falloffs and the BF bound} \label{subsec:BF}
The asymptotic assumptions in equation \eqref{eq:asymptotic} specify convergence to an AdS extremum, but do not by themselves impose a particular scalar boundary condition or require perturbative stability of that extremum. To make this distinction explicit, define $m_f^2:=V''(\phif)$ and $L_f:=\Hf^{-1}$. Linearizing the scalar equation around the asymptotic configuration gives, to leading order, $\delta\phi''+3\Hf\delta\phi'-m_f^2\delta\phi=0$ with $\delta\phi:=\phi-\phif$. The characteristic exponents are
\begin{equation}
\Delta_\pm=\frac32\pm\sqrt{\frac94+m_f^2L_f^2};
\label{eq:AdS-dimensions}
\end{equation}
so, when the roots are real and distinct, the leading linearized falloffs take the form
\begin{equation}
\delta\phi\sim
A e^{-\Delta_-\Hf\xi}
+B e^{-\Delta_+\Hf\xi}.
\label{eq:twomodes}
\end{equation}
The coefficients $A$ and $B$ are fixed by the solution and the imposed boundary condition; convergence to $\phif$ requires the absence of any non-decaying or growing mode. Equivalently, for an asymptotic coordinate $z\sim e^{-\Hf\xi}$, the two branches scale as $z^{\Delta_-}$ and $z^{\Delta_+}$. At BF saturation, $m_f^2L_f^2=-9/4$, the two roots coincide and the second independent linearized solution acquires the usual logarithmic factor. The standard BF bound in four bulk dimensions is
\begin{equation}
m_f^2L_f^2\geq-\frac94.
\label{eq:BF-bound}
\end{equation}
For $m_f^2L_f^2>0$, one has $\Delta_-<0$ and only the $\Delta_+$ branch decays. For $-9/4<m_f^2L_f^2<0$, both exponents are positive, so an $\AdS_4$ local maximum can admit decaying linearized scalar modes. In the narrower interval $-9/4<m_f^2L_f^2<-5/4$, both branches can be admissible with suitable boundary conditions, corresponding to the standard and alternate quantizations \cite{BreitenlohnerFreedman1982}, \cite{KlebanovWitten1999}. The precise boundary-value problem therefore requires more information than the convergence condition in equation \eqref{eq:asymptotic} alone. Theorem~\ref{thm:general} is a statement about classical regular solutions satisfying equation \eqref{eq:asymptotic}. Its proof neither assumes the BF bound nor selects one of the two scalar falloffs. It consequently applies to any solution in this class, including one subject to a more restrictive admissible AdS boundary condition. It does not, by itself, establish stability of the endpoint or compatibility with a specified holographic variational principle; those questions require a separate boundary-condition and stability analysis. For a systematic treatment of the quantum (in)stability of maximally symmetric space-times, including the role of the boundary conditions, see \cite{Ghosh2023}.\\
For the four degree-twelve examples in Section~\ref{sec:degree12}, the tabulated values of $\Delta(\varphi_2)$ imply the dimensionless masses shown in Table~\ref{tab:BF}. All four lie above the BF bound and within the mass window in which both standard and alternate quantizations may be admissible, subject to the choice of boundary conditions. This establishes that these maxima are not excluded by the linear BF criterion, but it does not select a boundary quantization or establish nonlinear stability. \\
\begin{table}[t]
\centering
\caption{Linearized $\AdS_4$ dimensions and dimensionless masses at the
degree-twelve asymptotic maxima. The source values are
$\Delta_+=\Delta(\varphi_2)$ as displayed in \cite{Ghosh2021};
$\Delta_-=3-\Delta_+$ and $m_f^2L_f^2=\Delta_+(\Delta_+-3)$.}
\label{tab:BF}
\begin{tabular}{cccc}
\toprule
Sample & $\Delta_+$ & $\Delta_-$ & $m_f^2L_f^2$ \\
\midrule
1 & 1.83 & 1.17 & $-2.1411$ \\
2 & 1.86 & 1.14 & $-2.1204$ \\
3 & 2.10 & 0.90 & $-1.8900$ \\
4 & 2.11 & 0.89 & $-1.8779$ \\
\bottomrule
\end{tabular}
\end{table}
Introduce the logarithmic expansion rate $f$, the mechanical energy $E$ and the local AdS rate $H$ (positivity of $E$, so that $H$ is real, is verified below),
\begin{equation}
f:=\frac{\rho'}{\rho},\qquad
E:=\frac12\phi'^2-V(\phi),\qquad
H:=\sqrt{E/3}.
\label{eq:defs}
\end{equation}
The constraint gives $f^2=\rho^{-2}+H^2$. Differentiating the field equations yields
\begin{equation}
f'=-\frac1{\rho^2}-\frac12\phi'^2<0,\qquad
E'=-3f\phi'^2.
\label{eq:identities}
\end{equation}
Because $f\to\Hf>0$ and $f$ is strictly decreasing, $f(\xi)>\Hf>0$ for every finite $\xi>0$; in particular, $\rho$ grows without bound, so $\rho^{-2}\to0$ and $E=3(f^2-\rho^{-2})\to3\Hf^2=-V_f>0$. With $E'=-3f\phi'^2\le0$, this gives $E(\xi)\ge-V_f>0$ throughout the solution, so $H$ is real and strictly positive, and differentiating its definition gives
\begin{equation}
H'=-\frac{f}{2H}\phi'^2.
\label{eq:Hprime}
\end{equation}

\section{The general potential-only obstruction}\label{sec:general}
This section proves the general criterion (Theorem~\ref{thm:general}), its self-consistent strengthening (Theorem~\ref{thm:general-selfconsistent}) and the last-passage refinement (Theorem~\ref{thm:selfcons}), and records the normalization conventions used in the applications. We first establish the endpoint and center facts needed to integrate the energy identity.

\begin{lemma}[Vanishing scalar velocity at the AdS end]\label{lem:phiprime}
Under the assumptions of Section~\ref{sec:setup}, $\phi'(\xi)\to0$ as $\xi\to\infty$.
\end{lemma}

\begin{proof}
Write the scalar equation as $y'+3fy=V'(\phi)$ with $y=\phi'$. Given $\epsilon>0$, convergence of $\phi$ and continuity of $V'$ imply that there is $R$ such that $|V'(\phi(\xi))|<\epsilon$ for $\xi\ge R$. Since $f(\xi)>\Hf$, variation of constants gives, for $\xi\ge R$,
\[
|y(\xi)|\le |y(R)|e^{-3\Hf(\xi-R)}
+\epsilon\int_R^\xi e^{-3\Hf(\xi-s)}\dd s
\le |y(R)|e^{-3\Hf(\xi-R)}+\frac{\epsilon}{3\Hf}.
\]
Taking the limit superior and then letting $\epsilon\to0$ proves $\phi'(\xi)\to0$.
\end{proof}

\emph{Role.} The AdS friction never switches off, so the field reaches the extremum at rest. This fixes $E(\infty)=-V_f$ and therefore the gravitational budget used throughout the section.

\begin{lemma}[Nontrivial center data]\label{lem:center}
For a nonconstant regular solution, $V'(\phi_0)\ne0$ and $V(\phi_0)<V_f$.
\end{lemma}

\begin{proof}
If $V'(\phi_0)=0$, the regular-center integral equation
\[
\phi'(\xi)=\rho(\xi)^{-3}\int_0^\xi\rho(s)^3V'(\phi(s))\dd s
\]
can be used without invoking ordinary ODE uniqueness at the singular point $\xi=0$. Since $\rho(\xi)=\xi+O(\xi^3)$, there are positive constants $c_1,c_2$ such that $c_1\xi\leq\rho(\xi)\leq c_2\xi$ for sufficiently small $\xi$. Local Lipschitz continuity of $V'$ and $V'(\phi_0)=0$ give $|V'(\phi(s))|\leq L|\phi(s)-\phi_0|$. Put
\[
M(\epsilon):=\sup_{0\leq s\leq\epsilon}|\phi(s)-\phi_0|.
\]
The integral equation then implies $|\phi'(\xi)|\leq C\xi M(\epsilon)$ for $0<\xi\leq\epsilon$, with a constant $C$ independent of sufficiently small $\epsilon$. Integrating once more gives
\[
M(\epsilon)\leq C'\epsilon^2M(\epsilon),
\qquad C':=\tfrac12 C.
\]
Here $C'$ is independent of all sufficiently small $\epsilon$: it depends only on the fixed local Lipschitz constant for $V'$, the fixed constants $c_1,c_2$ in the two-sided bound for $\rho/\xi$, and the integral-equation estimate above. Choosing $\epsilon$ so
that $C'\epsilon^2<1$ forces $M(\epsilon)=0$. Thus $\phi=\phi_0$ in a neighborhood of the center, and standard uniqueness for the nonsingular system at any $\xi>0$ extends the constant solution globally. A nonconstant solution must therefore have
$V'(\phi_0)\ne0$. By Lemma~\ref{lem:phiprime}, $E(\infty)=-V_f$. Since $E'=-3f\phi'^2$ and $f>0$, $E(0)>E(\infty)$ for a nonconstant solution, so $-V(\phi_0)>-V_f$.
\end{proof}

\emph{Role.} The starting point is not free: a bounce must begin off-extremum and strictly below the false-vacuum energy. This is what makes the admissible-center set $\Ccal$ bounded in the applications of Sections~\ref{sec:quartic}--\ref{sec:degree12}.

\begin{lemma}[Field-space ordering along every connecting solution]\label{lem:ordering}
For every nonconstant solution satisfying the assumptions and every field value $u$ strictly between $\phi_0$ and $\phif$,
\begin{equation}
V(u)>V(\phi_0).
\label{eq:ordering}
\end{equation}
\end{lemma}

\begin{proof}
Integrating \eqref{eq:identities} from the center to $\xi$ gives
\begin{equation}
V(\phi(\xi))-V(\phi_0)=\frac12\phi'(\xi)^2+3\int_0^\xi f(s)\phi'(s)^2\dd s.
\label{eq:Vordering}
\end{equation}
The right-hand side (RHS) is strictly positive for every $\xi>0$ for a nonconstant solution. By continuity, the trajectory attains every field value strictly between its center value and its asymptotic value at some finite radius. Equation~\eqref{eq:ordering} follows. This argument does not require the trajectory to be globally monotone.
\end{proof}

\emph{Role.} Dissipation forbids the path from dipping below its starting energy. This excludes centers lying beyond the true minimum and is what collapses $\Ccal$ to a single interval for the quartic model in Section~\ref{sec:quartic}.

Define the positive-part barrier density and its field-space cost by
\begin{equation}
W_f(u):=\sqrt{2[V(u)-V_f]_+},\qquad
B_f(\phi_0):=\left|\int_{\phif}^{\phi_0}W_f(u)\dd u\right|,
\label{eq:Bf}
\end{equation}
where $[x]_+=\max(x,0)$. Also set $H_0:=\sqrt{-V(\phi_0)/3}$, which is real for a nontrivial solution by Lemma~\ref{lem:center}.

\begin{theorem}[General necessary condition for a regular AdS bounce]\label{thm:general}
Every nonconstant, regular $O(4)$-symmetric solution satisfying the assumptions of Section \ref{sec:setup} must obey
\begin{equation}
 B_f(\phi_0)<2\,\delta H.
\label{eq:maincriterion}
\end{equation}
Throughout the paper, we abbreviate the gravitational budget at the center by
\begin{equation}
\delta H:=H_0-H_f.
\label{eq:deltaH-def}
\end{equation}
and its maximum value (attained when the center approaches the true vacuum) by
\begin{equation}
\delta H_t := H_t - H_f
\label{eq:deltaHt-def}
\end{equation}

Moreover its center value belongs to
\begin{equation}
\Ccal:=\left\{\phi:\ V(\phi)<V_f,\ V'(\phi)\ne0,\quad
V(u)>V(\phi)\ \text{for every }u\text{ strictly between }\phi\text{ and }\phif\right\}.
\label{eq:Cset}
\end{equation}
Consequently, if no $\phi\in\Ccal$ satisfies \eqref{eq:maincriterion}, no nonconstant regular bounce with the prescribed AdS end exists.
\end{theorem}
No monotonicity assumption on $\phi(\xi)$ enters this theorem.

\begin{proof}
By Lemma~\ref{lem:phiprime}, $H(\infty)=\Hf$. Integrating \eqref{eq:Hprime} gives
\begin{equation}
\delta H=\frac12\int_0^\infty\frac fH\phi'^2\dd\xi.
\label{eq:H-dissipation-integral}
\end{equation}
Since $f^2=H^2+\rho^{-2}$, one has $f/H>1$, and therefore
\begin{equation}
\int_0^\infty\phi'^2\dd\xi<2\, \delta H.
\label{eq:uppergrad}
\end{equation}
On the other hand, monotonicity of $E$ and its limiting value imply $E(\xi)\ge -V_f$, hence
\begin{equation}
\frac12\phi'(\xi)^2\ge V(\phi(\xi))-V_f,
\label{eq:pointwise}
\end{equation}
and thus $|\phi'(\xi)|\ge W_f(\phi(\xi))$. Along any continuous path from $\phi_0$ to $\phif$, every field value $u$ strictly
between the endpoints is attained at least once. The one-dimensional (1D) area formula therefore gives, for every nonnegative measurable function $g$,
\[
\int_0^\infty g(\phi)|\phi'|\dd\xi=\int_{\mathbb R}g(u)N(u)\dd u,
\]
where $N(u)$ counts the preimages of $u$ along the radial profile, with multiplicity. Since $N(u)\ge1$ for almost every $u$ between the endpoints,
\[
\int_0^\infty g(\phi)|\phi'|\dd\xi
\ge\int_{\min(\phi_0,\phi_f)}^{\max(\phi_0,\phi_f)}g(u)\dd u.
\]
Applying this to $g=W_f$ and using \eqref{eq:pointwise} yields
\[
\begin{aligned}
\int_0^\infty\phi'^2\dd\xi
=\int_0^\infty|\phi'|\,|\phi'|\dd\xi & \ge\int_0^\infty W_f(\phi)|\phi'|\dd\xi\\
&\ge\left|\int_{\phif}^{\phi_0}W_f(u)\dd u\right|=B_f(\phi_0).
\end{aligned}
\]
Together with \eqref{eq:uppergrad}, this proves \eqref{eq:maincriterion}. The center restrictions follow from Lemmas~\ref{lem:center} and~\ref{lem:ordering}.
\end{proof}

\emph{Role.} The left side is the least motion needed to cross the barrier; the right side is the most the AdS geometry can supply. A violation at every admissible center is a proof of non-existence, and this is the test applied in Sections~\ref{sec:quartic}--\ref{sec:degree12} and~\ref{sec:benchmark}.

\begin{remark}\label{rem:necessary}
The criterion is a necessary condition. If it is satisfied, no conclusion about existence follows. Its contrapositive is useful: a strict violation at every admissible center proves non-existence. No TW approximation, shooting approximation or monotonicity assumption enters Theorem~\ref{thm:general}.
\end{remark}

\subsection*{A non-monotone self-consistent strengthening}
The estimate $E(\xi)\ge -V_f$ can be sharpened by retaining the scalar-gradient energy that remains beyond radius $\xi$. Define
\begin{equation}
Q(\xi):=\int_\xi^\infty\phi'(s)^2\,\dd s,
\qquad
B_f(u):=\left|\int_{\phi_f}^{u}W_f(v)\,\dd v\right|,
\label{eq:Q-Bf}
\end{equation}
where $W_f$ is as in \eqref{eq:Bf}; this extends $B_f$ to a variable upper limit and agrees with \eqref{eq:Bf} at $u=\phi_0$. The pointwise estimate \eqref{eq:pointwise} gives $|\phi'|\ge W_f(\phi)$. Hence, the total variation of a primitive of $W_f$ along the tail gives
\begin{equation}
Q(\xi)\ge\int_\xi^\infty W_f(\phi)|\phi'|\,\dd s\ge B_f(\phi(\xi)).
\label{eq:tail-action}
\end{equation}
Moreover, \eqref{eq:Hprime} and $f/H>1$ at finite radius imply
\begin{equation}
H(\xi)-H_f=\frac12\int_\xi^\infty\frac fH\phi'^2\,\dd s\ge\frac12Q(\xi).
\label{eq:H-tail-Q}
\end{equation}
Using $\frac12\phi'^2=3H^2+V(\phi)$ and $3H_f^2=-V_f$, we therefore obtain
\begin{equation}
|\phi'|\ge W_{\rm sc}(\phi),\qquad
W_{\rm sc}(u):=\sqrt{\left[2(V(u)-V_f)+6H_fB_f(u)+\frac32B_f(u)^2\right]_+}.
\label{eq:Wsc}
\end{equation}

\begin{theorem}[General non-monotone self-consistent necessary condition]
\label{thm:general-selfconsistent}
Every nonconstant regular solution satisfying the asymptotically AdS assumptions of Theorem~\ref{thm:general} obeys
\begin{equation}
\mathcal B_{\rm sc}(\phi_0):=
\left|\int_{\phi_f}^{\phi_0}W_{\rm sc}(u)\,\dd u\right|
<2\,\delta H.
\label{eq:general-selfconsistent-condition}
\end{equation}
No monotonicity or finite-total-variation assumption on $\phi(\xi)$ is required.
\end{theorem}

\begin{proof}
By equation \eqref{eq:Wsc},
\[
\int_0^\infty\phi'^2\,\dd\xi
\ge\int_0^\infty W_{\rm sc}(\phi)|\phi'|\,\dd\xi
\ge\left|\int_{\phi_f}^{\phi_0}W_{\rm sc}(u)\,\dd u\right|,
\]
where the last step follows by applying the area formula on compact radial intervals $[0,R]$, letting $R\to\infty$ and using $\phi(R)\to\phi_f$; the nonnegative integrand permits this monotone limit. Combining this lower bound with the strict energy-dissipation upper bound \eqref{eq:uppergrad} proves the theorem.
\end{proof}

\emph{Role.} Part of the dissipation is still ahead of the field at radius $\xi$; charging for it in advance raises the cost. This is the functional certified on the $16$ sextic samples (Section~\ref{sec:sextic}) and used for the continuous Wong band (Section~\ref{sec:benchmark}). Since $B_f\ge0$, one has $W_{\rm sc}\ge W_f$ pointwise. Thus, this condition is at least as strong as the basic barrier condition, but it remains necessary rather than sufficient. It is an explicit integral functional of the potential and does not solve, or replace, the Boucher--Abbott--Park initial-value problem.

\subsection*{A stronger one-sided last-passage refinement}
The explicit functional $\mathcal B_{\rm sc}$ is convenient for rational upper-bound certificates. A stronger, generally implicit lower bound follows by retaining the full tail dissipation and comparing it along the last passage through each field value. This refinement is distinct from the explicit $\mathcal B_{\rm sc}$ test and is retained here because it supplies the sharper Wong fixed-parameter certificates in the companion archive. For $\phi_0>\phi_f$, put $G_0=\phi_0-\phi_f$ and define
\begin{equation}
D(g)=V(\phi_f+g)-V_f,\qquad
h(g,t)=\sqrt{[2D(g)+6H_ft+\tfrac32t^2]_+}.
\label{eq:Dh-def}
\end{equation}
Define the minimal nonnegative solution $T_*$ by monotone Picard iteration, rather than relying on uniqueness of a possibly non-Lipschitz square-root initial-value problem:
\begin{equation}
T_0(g)=0,\qquad
T_{n+1}(g)=\int_0^g h(s,T_n(s))\,\dd s,
\qquad T_*(g)=\lim_{n\to\infty}T_n(g).
\label{eq:selfcons-picard}
\end{equation}

\emph{Growth bound.} On a fixed finite interval $0\le g\le G$, continuity of $D$ gives a constant $C_G>0$ such that $0\le h(g,t)\le C_G(1+t)$ for all $t\ge0$.

\emph{Supersolution.} The function $Y(g)=e^{C_G g}-1$ satisfies $Y(g)=\int_0^g C_G(1+Y(s))\,\dd s\ge\int_0^g h(s,Y(s))\,\dd s$, so it is an integral supersolution. As $h$ is nondecreasing in $t\ge0$, induction gives $0\le T_n\le Y$ and $T_{n+1}\ge T_n$.

\emph{Passage to the limit.} The pointwise monotone limit is finite; dominated convergence then gives $T_*(g)=\int_0^g h(s,T_*(s))\,\dd s$. In particular, $T_*$ is absolutely continuous and satisfies the differential equation below almost everywhere.

\emph{Minimality.} If $U\ge0$ is any other solution of this integral equation, induction gives $T_n\le U$, so $T_*\le U$: this is the minimal nonnegative solution. Equivalently, $T_*$ satisfies
\begin{equation}
T_*'(g)=\sqrt{[2D(g)+6H_fT_*(g)+\tfrac32T_*^2(g)]_+},\qquad T_*(0)=0
\label{eq:selfcons}
\end{equation}
where the derivative is understood almost everywhere (and classically wherever the RHS is continuous).

\begin{theorem}[One-sided last-passage self-consistent condition]
\label{thm:selfcons}
Every nonconstant regular solution satisfying the asymptotically AdS assumptions of Theorem~\ref{thm:general} and with $\phi_0>\phi_f$ obeys
\begin{equation}
T_*(\phi_0-\phi_f)\le\int_0^\infty\phi'^2\,\dd\xi<2\,\delta H.
\label{eq:selfconscrit}
\end{equation}
For $\phi_0<\phi_f$, the same statement applies after reflecting the field coordinate and replacing $D(g)$ by $V(\phi_f-g)-V_f$. No monotonicity or finite-total-variation assumption on the radial profile is imposed.
\end{theorem}

\begin{proof}
Write $Q(\xi)=\int_\xi^\infty\phi'^2\dd s$. The energy identity gives
\[
H(\xi)-H_f=\frac12\int_\xi^\infty\frac{f}{H}\phi'^2\dd s\ge\frac12Q(\xi),
\]
so, using $H^2-H_f^2\ge H_fQ+Q^2/4$,
\begin{equation}
|\phi'(\xi)|\ge h(\phi(\xi)-\phi_f,Q(\xi)).
\label{eq:lastpass-pointwise}
\end{equation}
For $u\in(\phi_f,\phi_0)$ let $\xi_u=\max\{\xi\ge0:\phi(\xi)=u\}$. This maximum exists: the level set is nonempty by continuity, closed and bounded because $\phi(\xi)\to\phi_f<u$. By definition, $\phi(\xi)<u$ for $\xi>\xi_u$. If $u_1<u_2$, then $\xi_{u_2}\le\xi_{u_1}$. Thus $\Lambda(u):=Q(\xi_u)$ is nondecreasing in $u$. For $v\in(u_1,u_2)$, its last-passage point lies in $[\xi_{u_2},\xi_{u_1}]$. The 1D area formula applied to the $C^1$ function $\phi$ on this interval gives
\[
\begin{aligned}
\Lambda(u_2)-\Lambda(u_1)
&=\int_{\xi_{u_2}}^{\xi_{u_1}}\phi'^2\,\dd\xi \ge\int_{u_1}^{u_2}|\phi'(\xi_v)|\,\dd v\\
&\ge\int_{u_1}^{u_2}h(v-\phi_f,\Lambda(v))\,\dd v \ge\int_{u_1}^{u_2}h(v-\phi_f,\Lambda(u_1))\,\dd v.
\end{aligned}
\]
The area formula counts all preimages; retaining only the last-passage preimage gives the first inequality. Set $L(g)=\Lambda(\phi_f+g)$ for $0<g<G_0$. To justify the endpoint at zero, fix $0<\delta<g<G_0$ and take partitions $\delta=g_0<g_1<\cdots<g_N=g$. Summing the preceding inequality gives
\[
L(g)-L(\delta)\ge\sum_{j=0}^{N-1}\int_{g_j}^{g_{j+1}}h(s,L(g_j))\,\dd s.
\]
As the mesh tends to zero, the step functions $L(g_j)$ converge to $L(s)$ at every continuity point of the monotone function $L$. There are at most countably many exceptional points, and the integrands are uniformly bounded on $[\delta,g]$ because $L$ is bounded there by $Q(0)$ and $h$ is continuous. Dominated convergence therefore yields
\[
L(g)-L(\delta)\ge\int_\delta^g h(s,L(s))\,\dd s.
\]
Letting $\delta\downarrow0$ and using $L(0+):=\lim_{\delta\downarrow0}L(\delta)\ge0$ gives $L(g)\ge\int_0^g h(s,L(s))\,\dd s$. Since $T_0=0\le L$, induction using monotonicity of $h$ gives $T_n\le L$ for every Picard iterate. Taking the monotone limit gives
$T_*(g)\le L(g)$. Finally, $Q(0)\ge Q(\xi_u)=\Lambda(u)$ for every $u<\phi_0$; letting $u\uparrow\phi_0$ and using continuity of $T_*$ gives $Q(0)\ge T_*(G_0)$. The strict upper bound is equation \eqref{eq:uppergrad}. No total-variation assumption has entered.
\end{proof}

\emph{Role.} Keeping the whole remaining dissipation and following the last visit to each field value, gives the sharpest cost used here. It supplies the fixed-parameter Wong certificates (Section~\ref{sec:benchmark}) and the field-rescaling factors (Section~\ref{sec:sextic}).

\begin{proposition}[Relation to Boucher's equation and ordering of the tests]
\label{prop:boucher}
Let $\widetilde H(g)=H_f+\tfrac12T_*(g)$. Wherever the radicand in equation \eqref{eq:selfcons} is positive,
\begin{equation}
2\widetilde H'^2-3\widetilde H^2=V(\phi_f+g),\qquad \widetilde H(0)=H_f.
\label{eq:boucher-eq}
\end{equation}
Moreover, $T_*(G_0)<2\, \delta H$ is equivalent to $V(\phi_0)+3\widetilde H(G_0)^2<0$, so the real Boucher branch cannot extend to the center value. In addition,
\begin{equation}
T_*(G_0)\ge\mathcal B_{\rm sc}(\phi_0)\ge B_f(\phi_0).
\label{eq:Tstar-dominates-Bsc}
\end{equation}
Thus, the $T_*$ test is at least as strong as the explicit $\mathcal B_{\rm sc}$ test, which in turn is at least as strong as the basic barrier test.
\end{proposition}

\begin{proof}
Since $6H_f^2=-2V_f$,
\[
T_*'^2=2D+6H_fT_*+\tfrac32T_*^2=2V+6\widetilde H^2,
\]
which gives the Boucher equation wherever the radicand is positive. The budget comparison is equivalent to $\widetilde H(G_0)<H_0=\sqrt{-V(\phi_0)/3}$. For the ordering, the Picard equation and $D(g)$ imply $T_*'\ge W_f(\phi_f+g)$, hence
$T_*\ge B_f$. Substituting this into the RHS of the ODE gives $T_*'\ge W_{\rm sc}$; integration yields equation~\eqref{eq:Tstar-dominates-Bsc}. The comparisons are lower-bound statements; passing any one of these necessary tests does
not establish a bounce.
\end{proof}

\emph{Role.} The three tests are nested, so a violation of the weakest already excludes. The cost functional is also the minimal Boucher branch in disguise, which is why the integral tests can be compared with the fake-superpotential criterion without proving its converse.

\begin{remark}[Scope of the $T_*$ branch]\label{rem:Tstar-branch}
The minimal branch encoded by $T_*$ obeys the equality-form Boucher equation wherever its radicand is strictly positive. If this particular branch remains real through the center, then its endpoint value necessarily satisfies $T_*(G_0)\ge 2\, \delta H$, in
direct agreement with the strict necessary inequality in Theorem~\ref{thm:selfcons}; hence such a center is excluded. This statement concerns the branch generated by the minimal Picard solution, not every possible branch of the non-Lipschitz Boucher
initial-value problem. The existence of a separate fake-superpotential function satisfying Boucher's inequality remains an independent sufficient positive-energy criterion. We do not prove the PA converse that failure of a branch
necessarily produces a bounce; their argument uses additional assumptions/approximations and is treated only as a numerical diagnostic below.
\end{remark}

\begin{corollary}[Field rescaling for the $T_*$ test]\label{cor:scaling}
Let $V_s(\phi)=V(\phi_f+(\phi-\phi_f)/s)$ for $s\ge1$. Suppose the candidate-center set of $V$ is contained in $(a,\phi_t)$, where $\phi_t$ is the true minimum on the relevant center side and $a$ is the first crossing of $V=V_f$ to the right of the barrier, and
define the displacement variables $g_a:=a-\phi_f$ and $g_t:=\phi_t-\phi_f$. Assume in addition that $V(\phi)\ge V_t$ throughout the candidate-center set, where $V_t=V(\phi_t)<0$ and $H_t:=\sqrt{-V_t/3}$. Then $T_*^{V_s}(s g)\ge sT_*^V(g)$. Consequently, if $sT_*^V(g_a)>2\,\delta H_t$, the stretched potential has no regular bounce with a center in the stretched candidate set $(\phi_f+s g_a,\phi_f+s g_t)$.
\end{corollary}

\begin{proof}
Since $D_{V_s}(sg)=D_V(g)$, putting $\tau(g)=T_*^{V_s}(sg)/s$ gives
\[
\tau'=\sqrt{[2D(g)+6H_fs\tau+\tfrac32s^2\tau^2]_+}
\ge\sqrt{[2D(g)+6H_f\tau+\tfrac32\tau^2]_+},
\]
where $s\ge1$ is used. Monotone comparison of the Picard iterates implies $\tau\ge T_*^V$. The candidate set is stretched to $(\phi_f+s g_a,\phi_f+s g_t)$. Since $T_*^{V_s}$ is nondecreasing in its displacement argument (by equation \eqref{eq:selfcons} its almost-everywhere derivative is the nonnegative square root on the RHS; the same holds for $T_*^V$), its value at every admissible
stretched center is at least $sT_*^V(g_a)$. On the other hand, the additional assumption $V(\phi)\ge V_t$ on the candidate-center set implies $H_0\le H_t$ there. Thus, the assumed strict inequality $sT_*^V(g_a)>2\,\delta H_t$ contradicts the necessary condition
$T_*^{V_s}(G_0)<2\, \delta H$ throughout the stretched candidate set.
\end{proof}

\emph{Role.} Stretching the potential in field space raises the cost faster than the budget, so beyond an explicit factor, every center is excluded. This produces the field-rescaling table of Section~\ref{sec:sextic}; it is a statement about the stretched potentials, not about the unscaled benchmarks.

\paragraph{Ghosh normalization.}
The sextic examples are quoted in the normalization of Ghosh \cite{Ghosh2021}. Their field and potential are related to the $\kappa=1$ convention used in Sections~\ref{sec:setup}--\ref{sec:weighted} by $\varphi=\sqrt2\,\phi$ and $V_G(\varphi)=2V(\varphi/\sqrt2)$.
Consequently, $E_G=\frac12\varphi'^2-V_G=2E$, $H_G=\sqrt{E_G/6}=H$ and $Q_G=2Q$. The barrier primitive also rescales as $B_f^{(G)}=2B_f$, so the Ghosh-normalized criterion below is exactly the same condition expressed in their variables. The same argument gives
\begin{equation}
H_G-H_f\ge\frac14Q_G,\qquad
W_{\rm sc}^{(G)}(u)=\sqrt{\left[2(V_G(u)-V_{G,f})+6H_fB_f^{(G)}(u)
+\frac34(B_f^{(G)}(u))^2\right]_+},
\label{eq:Wsc-G}
\end{equation}
where $B_f^{(G)}(u)=\left|\int_{\varphi_f}^{u}\sqrt{2[V_G(v)-V_{G,f}]_+}\,\dd v\right|$. The necessary condition is $\mathcal B_{\rm sc}^{(G)}<4\,\delta H$, with $\mathcal B_{\rm sc}^{(G)}=2\mathcal B_{\rm sc}$ under the field redefinition above.

\emph{Role.} This is bookkeeping only: it lets the published sextic and degree-twelve data be fed into the same test, with no change of content. Table~\ref{tab:normalizations} collects the conventions used in the paper and the form taken by the basic necessary condition in each of them. Passing from one convention to another rescales both the barrier cost and the gravitational budget by the same factor,
so the content of the condition is unchanged; only its appearance differs.

\begin{table}[ht]
\centering\small
\caption{Conventions used in this paper and the form of the basic necessary condition in
each. At an AdS extremum $H=\sqrt{-V/3}$ in the $\kappa=1$ and Wong conventions \cite{Existence2017}, and
$H=\sqrt{-V_G/6}$ in the Ghosh convention \cite{Ghosh2021}; at the barrier top, where $V_{\rm top}>0$,
$H_{\rm top}=\sqrt{V_{\rm top}/3}$. The
numerical content of the conditions agrees because the field-space cost and
gravitational budget rescale by the same factor.}\label{tab:normalizations}
\begin{tabular}{@{}>{\raggedright\arraybackslash}p{2.9cm}>{\raggedright\arraybackslash}p{3.1cm}>{\raggedright\arraybackslash}p{4.3cm}>{\raggedright\arraybackslash}p{4.3cm}@{}}
\toprule
Convention & Parameters & Conversion to $\kappa=1$ & Form of the condition\\
\midrule
$\kappa=1$ (Sections~\ref{sec:setup}--\ref{sec:weighted}, \ref{sec:general2}) & $V_f=V(\phif)$, $H_f=\sqrt{-V_f/3}$ & reference convention & $B_f(\phi_0)<2\, \delta H$\\
Ghosh et al.\ (Sections~\ref{sec:sextic} and~\ref{sec:degree12}) & $\varphi_f=0$, $V_{G,f}=-6$, $H_f=1$ & $\varphi=\sqrt2\,\phi$, $V_G(\varphi)=2V(\varphi/\sqrt2)$ & $B_f^{(G)}(\varphi_0)<4\, \delta H$, i.e.\ $B_f^{(G)}<4\big[\sqrt{-V_G(\varphi_0)/6}-1\big]$\\
Wong et al.\ (Section~\ref{sec:benchmark}) & $\kappa=1$, $H_{\rm top}=1$, $V=3[1+\beta\varepsilon^2B(x)]$, $x=\phi/\nu$, $\nu=\sqrt3\,\varepsilon$ & already in the $\kappa=1$ convention with $V_{\rm top}=3$ & $B_f(\phi_0)<2\, \delta H$, the same form as the first row\\
\bottomrule
\end{tabular}
\end{table}

\begin{corollary}[CdL limit]\label{cor:cdl}
Let $V_t=V(\phi_t)<0$ be the value at the true minimum $\phi_t$ and define
$H_t:=\sqrt{-V_t/3}$. Let
\[
\sigma_f:=\int_{\text{barrier region}}\sqrt{2[V(u)-V_f]}\,\dd u
\]
be the barrier integral over the region where $V>V_f$ between $\phif$ and the first crossing point of $V=V_f$. For centers beyond this crossing, the barrier integral in Theorem~\ref{thm:general} has reached its full value, so that $B_f(\phi_0)=\sigma_f$. The
center-dependent necessary condition is therefore $\sigma_f<2\, \delta H$. If $V_t$ is the minimum of the potential on the relevant center side, then $V(\phi_0)\ge V_t$ and hence $H_0\le H_t$. Consequently, a necessary condition for such a bounce is
\begin{equation}
\sigma_f<2\,\delta H_t=\frac{2}{\sqrt3}\left(\sqrt{|V_t|}-\sqrt{|V_f|}\right).
\label{eq:cdl-quenching}
\end{equation}
This is the CdL quenching inequality \cite{CDL1980}, \cite{MPW2017}, with the TW surface tension replaced by the exact barrier integral and without invoking a TW approximation. For a precise lemma delimiting the validity of the TW approximation itself, see \cite{Brown2018}. Writing $\epsilon=V_f-V_t$ and $S_1=\sigma_f$ (with $\kappa=1$), the quenching condition $\sigma_f\ge2\,\delta H_t$ is algebraically equivalent to $\epsilon\le\frac34\sigma_f^2+\sqrt{3|V_f|}\,\sigma_f$, which is the bound of AP \cite{AbbottPark1985}. They obtained this
relation from Boucher's construction for a potential split into a symmetric double well and a tilt. For $V_f=0$, it reduces to $\epsilon\le\frac34\kappa S_1^2$, the total quenching condition of CdL \cite{CDL1980}. For AdS vacua, the same TW condition $S_1\sqrt{6\pi G}\le\sqrt{-V_t}-\sqrt{-V_f}$ was derived by Parke  \cite{Parke1983}, who also assumes $O(4)$ symmetry and notes that otherwise his calculation gives only a lower bound on the nucleation rate.
\end{corollary}

\emph{Role.} In the TW regime, the exact barrier integral plays the role of the wall tension and the criterion collapses to the known gravitational-quenching bound. This is the consistency check that the new test reproduces established physics rather
than replacing it.

\begin{remark}[Relation to the tunneling-potential formalism]\label{rem:espinosa}
In Espinosa's formulation \cite{Espinosa2019}, the tunneling potential is
\[
V_{\rm tun}(\phi)=V-\frac12\phi'^2=-E,
\]
a function of $\phi$, not to be confused with the true-vacuum value $V_t$ of Corollary~\ref{cor:cdl}. Along a radial solution, $E$ is monotone because $E'=-3f\phi'^2\le0$. However, for $V_{\rm tun}$ to be a single-valued function of $\phi$, the scalar profile must be monotone on the trajectory under consideration. Accordingly, the comparison below is understood on monotone trajectories for which the
tunneling-potential formulation applies; it is not used as an assumption in the general theorems above. In this formulation, the quenching mechanism is encoded in the reality condition for
\[
\mathcal D=\sqrt{V_{\rm tun}'^2+6\kappa(V-V_{\rm tun})V_{\rm tun}}.
\]
Reality requires $|V_{\rm tun}'|\ge\sqrt{6\kappa(V-V_{\rm tun})(-V_{\rm tun})}$. Integrating along a monotone trajectory gives Espinosa's inequality
\[
V_f-V(\phi_0)\ge\int\sqrt{6\kappa(V-V_{\rm tun})(-V_{\rm tun})}\,\dd\phi.
\]
Since $V_{\rm tun}\le V_f$ and $V_f<0$, one has $V-V_{\rm tun}\ge V-V_f$ and $-V_{\rm tun}\ge|V_f|$. Thus, for $\kappa=1$, it implies
\[
B_f(\phi_0)\le\frac{V_f-V(\phi_0)}{\sqrt{3|V_f|}}=\frac{H_0^2-H_f^2}{H_f}.
\]
This is strictly weaker than Theorem~\ref{thm:general}, because
\[
\frac{H_0^2-H_f^2}{H_f}=2(H_0-H_f)\frac{H_0+H_f}{2H_f}>2(H_0-H_f).
\]
The TW quenching parameter of his formulation,
\[
\kappa_c=\frac{4(\sqrt{-V_f}-\sqrt{-V_t})^2}{3\sigma^2},
\]
with decay forbidden for $\kappa>\kappa_c$, is consistent with Corollary~\ref{cor:cdl}. In \cite{Espinosa2020}, the exact quenching criterion is the existence of the critical tunneling potential $V_{{\rm tun},c}$, the integral curve of $\mathcal D=0$,
\[
V_{\rm tun}'=-\sqrt{6\kappa(V-V_{\rm tun})(-V_{\rm tun})},
\]
started at $(\phi_+,V_+)$. With $V_{\rm tun}=-3\kappa f^2$, this is Boucher's equation $2f'^2-3\kappa f^2=V$, so it is the field-space form of the fake-superpotential criterion.
\end{remark}

\emph{Role.} This places the criterion relative to the two other languages used for gravitational quenching, and shows that the present test is the sharper of the two potential-only integral statements.

\section{Application I: the quartic reference potential}\label{sec:quartic}
\begin{figure}[t]
\centering
\includegraphics[width=\textwidth]{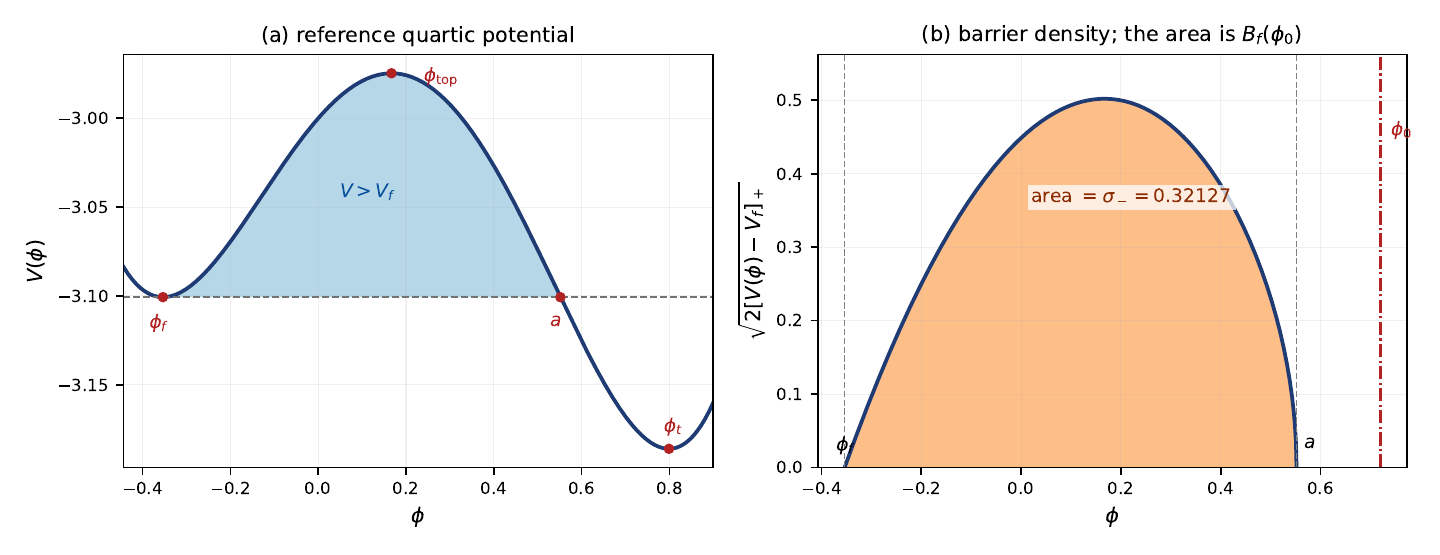}
\caption{The quartic reference potential of equation \eqref{eq:quartic} (left) and its barrier density $\sqrt{2[V(\phi)-V_f]_+}$ (right). The shaded region in the left panel is the part of the barrier above the false-vacuum level $V=V_f$, bounded by the first crossing $a$; the shaded area in the right panel is the barrier cost $B_f(\phi_0)=\sigma_-$, which is independent of the center once $\phi_0$ lies beyond that crossing. The vertical dash-dotted line marks a representative admissible center in $(a,\phi_t)$.}
\label{fig:quartic}
\end{figure}

We first apply the potential-only obstruction of Theorem~\ref{thm:general} to the quartic potential introduced in a preceding model-specific analysis by the author \cite{NaghdiQuarticModel2026},\footnote{Quartic potentials of this type arise in Kaluza--Klein reductions of 11D supergravity on $\AdS_4\times S^7/\mathbb{Z}_k$ \cite{Naghdi2024,Naghdi2026}, with the parameters subject to the specific relations imposed by the reduction. Alternatively, we may regard it as defining a phenomenological single-scalar model.}
\begin{equation}
V(\phi)=-3-\frac58\phi^2-\frac3{\sqrt6}\phi^3+\frac32\phi^4-F\phi,
\qquad F=\frac18-\frac1{\sqrt6}.
\label{eq:quartic}
\end{equation}
Its relevant stationary points are
\begin{align*}
\phif&\simeq-0.353761, & V_f&\simeq-3.100704,\\
\phi_{\rm top}&\simeq0.166986, & V_{\rm top}&\simeq-2.974666,\\
\phi_t&\simeq0.799147, & V_t&\simeq-3.186072.
\end{align*}
Here $\phif$ is the asymptotic AdS extremum prescribed as the end of the bounce, $\phi_{\rm top}$ is the intervening barrier maximum and $\phi_t$ is the deeper minimum; all three stationary values are negative, so all three extrema are $\AdS_4$. The corresponding scales are $\Hf\simeq1.016646$ and $H_t\simeq1.030546$. Throughout this section, point values are quoted to six decimals and bounds are
rounded outward; the full-precision values and the rational enclosures used by the certificates are recorded in the computational archive. The factorization
\begin{equation}
V(\phi)-V_f=\frac32(\phi-\phif)^2(\phi-a)(\phi-b),
\label{eq:quarticfactor}
\end{equation}
holds with $a\simeq0.551780$ and $b\simeq0.972237$. It shows that $V(\phi)<V_f$ only on $(a,b)$. We now identify the complete admissible-center set $\Ccal$ of \eqref{eq:Cset}. If $\phi_0\le a$, then $V(\phi_0)\ge V_f$ and the center is excluded by Lemma~\ref{lem:center}; the same holds for $\phi_0\ge b$. For $\phi_0\in(\phi_t,b)$, the segment from $\phif$ to $\phi_0$ contains the true minimum $\phi_t$, where $V(\phi_t)<V(\phi_0)$, so the ordering condition of Lemma~\ref{lem:ordering} fails. The endpoint $\phi_0=\phi_t$ is excluded because $V'(\phi_t)=0$. On the remaining interval $(a,\phi_t)$, the potential decreases monotonically from $V_f$ at $a$ to $V_t$ at $\phi_t$, so every $u$ strictly between $\phif$ and $\phi_0$ satisfies $V(u)>V(\phi_0)$ and the ordering condition holds. Hence, the complete candidate set is $\Ccal=(a,\phi_t)$ and on it, $V_t<V(\phi_0)<V_f$ and $\Hf<H_0:=\sqrt{-V(\phi_0)/3}<H_t$. The potential and its barrier density are shown in Figure~\ref{fig:quartic}.
For every candidate center, the barrier functional is the same constant,
\begin{equation}
B_f(\phi_0)=\sigma_-:=\int_{\phif}^{a}\sqrt{2(V(u)-V_f)}\,\dd u,
\label{eq:sigmaquartic}
\end{equation}
where the positive part in $W_f$ is inactive on $(\phif,a)$ because $V(u)>V_f$ there, and vanishes on $(a,\phi_0)$ because $V(u)<V_f$ there. The cost is thus center-independent, while the gravitational budget is not; the largest budget over $\Ccal$ is $2\,\delta H_t$. Outward-rounded interval arithmetic gives
\begin{equation}
\sigma_->0.321269,
\qquad
2\,\delta H_t<0.027801 ,
\label{eq:quartic-cert}
\end{equation}
with certified enclosure widths below $10^{-18}$. Hence, $\sigma_->2(H_t-\Hf)\ge2\, \delta H$ for every admissible center, with a certified separation exceeding $0.293468$, and $\sigma_-/[2\,\delta H_t]\simeq11.5565$. The barrier cost therefore exceeds the largest available gravitational budget by more than an order of magnitude: the geometry cannot supply even a tenth of the motion needed to cross, so the obstruction is not marginal. The necessary condition of Theorem~\ref{thm:general} is violated at every admissible center and we conclude
\[
\text{the potential \eqref{eq:quartic} admits no nonconstant regular
$O(4)$ bounce with asymptotic end }\phif .
\]
The other extremum cannot serve as an end: by Lemma~\ref{lem:center}, such a solution would require $V(\phi_0)<V_t$, which is impossible since $V_t$ is the global minimum of $V$. The exclusion is thus an analytic non-existence result supported by outward-rounded interval bounds; it uses no shooting calculation and no TW approximation. The factorization \eqref{eq:quarticfactor} reduces the barrier integral to closed-form antiderivatives, and the accompanying certificate evaluates that expression with rational enclosures of the algebraic endpoint data.

\paragraph{Supplementary interval checks.}
Two further interval certificates give independent strict no-go margins. In the first, on the segment from the barrier top to the convenient cut $\phi=0.3$, the certified lower bound on the dissipation required is $D_{\min}=3\Hf\,p_{\min}(0.3-\phi_{\rm top})\simeq0.188990$, where $p_{\min}=\sqrt{2[V(0.3)-V_f]}$, while the total energy released is $D_{\max}=V_f-V_t\simeq0.085368$.  One cannot dissipate more than is released and the certified separation is $D_{\min}-D_{\max}>0.103622$. The second uses the exact global curvature bound $V''\ge-2$, attained at $\phi=\sqrt6/12$, together with certified barrier widths. With $h:=V_{\rm top}-V_f\simeq0.126039$, the barrier height above the false-vacuum level, the integral comparison gives
\[
B_{\rm lower}=\frac{\pi h}{\sqrt2}>0.279987,
\qquad
2\,\delta H_t<0.027801,
\qquad
B_{\rm lower}-2\,\delta H_t>0.252186 .
\]
Both checks use outward-rounded interval arithmetic (50 decimal digits in the expanded check). They are supplementary certificates for the same exclusion, independent of the exact-rational construction below; the source files and numerical records are in the computational archive (\url{quartic/independent\_interval/cdl\_interval\_certificate\_v2.py} and \url{cdl\_integral\_interval\_certificate.py}).

\paragraph{Independent Boucher-function certificate.}
A logically independent route constructs a rational polynomial $\widetilde W(\phi)$ of degree $26$ on the exact rational interval
$x_0=-1043/3125$ and $x_e=199787/250000$, and verifies, by exact Taylor expansions on $800$ rational cells, that the Boucher residual satisfies
\[
R(\phi):=V(\phi)+3\widetilde W(\phi)^2-2\bigl(\widetilde W'(\phi)\bigr)^2
\ \ge\ \frac{\eta}{2}=10^{-3},
\qquad \eta:=2\times10^{-3},
\]
on the full interval; this is \eqref{eq:boucher-ineq} with $\kappa=1$. The coefficients of $V$ involving $\sqrt6$ are enclosed by
outward-rounded rational intervals, and the stationary points $\phif,\phi_t$ entering the endpoint and cofactor checks are enclosed by rational intervals of width $10^{-35}$. The required start and cofactor conditions are checked as well. The worst certified lower bound on $R$ is $1.127\times10^{-3}$, strictly above the required $10^{-3}$. The exact coefficients, cellwise data and an independent
checker are provided in \url{quartic/quartic\_boucher\_certificate.py}. The quartic exclusion thus rests on two logically distinct routes: the barrier-cost/gravitational-budget mismatch (with its two supplementary interval checks) and the degree-$26$ Boucher-function construction. No ordering between the two methods is assumed or needed.

\paragraph{Self-consistent numerical diagnostics (not certificates).}
For orientation, we also evaluated the explicit self-consistent functional of Theorem~\ref{thm:general-selfconsistent} in double precision. At the true-vacuum center, the ratio is $43.6$. We also record two level-set centers: the full radicand gives ratio $56$ at
$\phi_0=0.6708067240$, and omitting the quadratic term $\tfrac32B_f^2$ gives ratio $50$ at $\phi_0=0.6888215714$. The field values used for these evaluations are recorded by \url{quartic/quartic\_selfconsistent\_diagnostic.py}. These are double-precision diagnostics,
not certificates, and are used in neither exclusion proof.

\section{Application II: sextic potentials of Ghosh et al.}\label{sec:sextic}
We next test the basic necessary condition of Theorem~\ref{thm:general} on the three sextic families studied in Section~4.2 and Tables 1--2 of Ghosh et al. \cite{Ghosh2021}. We retain their scalar normalization $\varphi_f=0$, $V_f=-6$ and $H_f=1$. Their potential is
\begin{align}
V_0(\varphi)={}&-6-\frac{\Delta(3-\Delta)}2\varphi^2
+\frac{\Delta(1-\Delta)}{\varphi_t}\varphi^3
+\frac{\Delta^2(16-3\varphi_t^2)}{32\varphi_t^2}\varphi^4\notag\\
&+\frac{\Delta^2}{8\varphi_t}\varphi^5
-\frac{\Delta^2}{24\varphi_t^2}\varphi^6,
\label{eq:sexticbase}
\end{align}
with deformation
\begin{equation}
V(\varphi)=V_0(\varphi)-64v_0\frac{\varphi^3(\varphi_t-\varphi)^3}{\varphi_t^6}.
\label{eq:sexticdeform}
\end{equation}
Here $\Delta$ is the larger AdS scaling dimension at the false vacuum. Since the deformation is $O(\varphi^3)$ near the origin, it does not change the quadratic term, so $V''(0)=\Delta(\Delta-3)$; with $L_f=1$ in this normalization, this gives $m_f^2L_f^2=\Delta(\Delta-3)$ and hence $\Delta_+=\Delta$ in the notation of Section~\ref{subsec:BF} (and $\Delta_-=3-\Delta<0$, so only the $\Delta_+$ branch decays). The parameter $\varphi_t$ locates the further minimum and $v_0$ measures the deformation strength.

In this section, $V$ denotes the Ghosh-normalized potential and $\widehat V$ the $\kappa=1$ potential of Section~\ref{sec:setup}, related by $\phi=\varphi/\sqrt2$ and $\widehat V(\phi)=V(\sqrt2\phi)/2$. The barrier cost \eqref{eq:Bf} in their variables is $B_f^{(G)}=2B_f$, and the necessary condition reads $B_f^{(G)}(\varphi_0)<4[\sqrt{-V(\varphi_0)/6}-1]$. For these examples, the potential crosses the false-vacuum level at $\varphi=a$ between the false vacuum at $\varphi=0$ and the minimum at $\varphi_t$ (for the
two unbounded samples of Family~II, $\varphi_t$ is only a local minimum; see Remark~\ref{rem:Cf}). For centers in $(a,\varphi_t)$, the barrier cost is independent of the center,
\begin{equation}
\sigma=\int_0^a\sqrt{2[V(\varphi)+6]}\,\dd\varphi
=B_f^{(G)}(\varphi_0),
\label{eq:sigmasextic}
\end{equation}
where $V(\varphi)+6>0$ on $(0,a)$, so the positive part in $W_f$ is inactive there, and $V(\varphi)+6<0$ on $(a,\varphi_0)$, so that part of the field interval contributes nothing. Whether $(a,\varphi_t)$ contains the \emph{full} candidate
set depends on the parameters; this distinction is established in Remark~\ref{rem:Cf}. 

Since $V(\varphi_t)=-6(1+\Delta\varphi_t^2/24)^2$ for these potentials, one has $H_t=1+\Delta\varphi_t^2/24$, so the largest budget over $(a,\varphi_t)$, attained as $\varphi_0\to\varphi_t$, is $4\,\delta H_t=\Delta\varphi_t^2/6$. The maximum budgets are $5.0166666667$, $8.35$ and $0.3135416667$ for Families~I--III, respectively. Displayed decimals for certified bounds are rounded outward and the full rational data used in the certificates are recorded in the computational archive.

\begin{table}[ht]
\centering\small
\caption{Barrier-cost data for the three sextic families. The column
$\varphi_t-\varphi_0$ is the center-to-minimum separation computed from the
center values reported in Tables~1--2 of \cite{Ghosh2021}; $a$ and $\sigma$
are the corresponding crossing and barrier-cost evaluations. Most separations lie
far below the accuracy of the reported center values, so those rows should be
read as $\varphi_0=\varphi_t$ to the source accuracy.}
\label{tab:sextic}
\begin{tabular}{cccccc}
\toprule
Family & $(\Delta,\varphi_t)$ & $v_0$ & $\varphi_t-\varphi_0$ & $a$ & $\sigma$\\
\midrule
I&(30.1,1)&1&$4.0\times10^{-16}$&0.715973&3.115139\\
I&(30.1,1)&2&$5.0\times10^{-15}$&0.711046&3.024647\\
I&(30.1,1)&5&$4.0\times10^{-11}$&0.693910&2.740835\\
I&(30.1,1)&10&$1.5\times10^{-8}$&0.653247&2.218766\\
I&(30.1,1)&20&$3.5\times10^{-5}$&0.456667&1.028955\\
\midrule
II&(50.1,1)&0.5&$1.0\times10^{-26}$&0.763321&5.958554\\
II&(50.1,1)&1&$2.0\times10^{-26}$&0.762715&5.933051\\
II&(50.1,1)&2&$7.0\times10^{-25}$&0.761483&5.881765\\
II&(50.1,1)&5&$2.0\times10^{-19}$&0.757619&5.725601\\
II&(50.1,1)&10&$7.0\times10^{-18}$&0.750547&5.457102\\
\midrule
III&(30.1,0.25)&0.05&$5.0\times10^{-27}$&0.193622&0.219406\\
III&(30.1,0.25)&0.1&$9.0\times10^{-27}$&0.192930&0.214968\\
III&(30.1,0.25)&0.2&$1.5\times10^{-24}$&0.191430&0.205844\\
III&(30.1,0.25)&0.3&$7.0\times10^{-24}$&0.189745&0.196358\\
III&(30.1,0.25)&0.4&$6.0\times10^{-20}$&0.187830&0.186461\\
III&(30.1,0.25)&0.5&$2.0\times10^{-18}$&0.185623&0.176098\\
\bottomrule
\end{tabular}
\end{table}

For each of the 16 listed potentials, exact Sturm root counts with the displayed decimal parameters interpreted as rationals give two distinct roots of $V+6$ on $[0,\varphi_t]$ (the endpoint root $\varphi=0$ and the interior crossing $a$), and three distinct roots of $V'$ on that interval (the endpoint $0$, the barrier maximum $m$, and the minimum $\varphi_t$). Exact root isolation further establishes the ordering $0<m<a<\varphi_t$, so in particular $V'(\varphi)<0$ on $(a,\varphi_t)$. This establishes the structure of $V$ on $[0,\varphi_t]$ for these particular parameter choices.

Since $\sigma$ is center-independent while the budget $4\,\delta H$ increases with $\varphi_0$ on $(a,\varphi_t)$, the limiting value $\varphi_0\to\varphi_t$ is the hardest case: passing there implies passing at every center in $(a,\varphi_t)$. The comparisons below use the rational center inputs recorded in the computational archive. These inputs are distinct from the stationary endpoint, even though their separations from $\varphi_t$ are below the accuracy of the source tables. The certified budget comparisons are
performed at these center inputs directly. The condition tested at the values in Table~\ref{tab:sextic} is
$\sigma<4[\sqrt{-V(\varphi_0)/6}-1]$.
Using the central numerical estimates of the barrier integrals, the minimum over the samples in each family of the gap $\text{budget}-\text{cost}$ is approximately $1.90153$, $2.39145$ and $0.09414$ for Families I--III, respectively; these are point estimates, not the conservative certified lower bounds reported below. Thus, all 16 listed center/potential pairs pass the necessary condition. This is consistent with the regular bounces reported in \cite{Ghosh2021}; it is not an independent proof of their existence, and by itself it is neither an all-center non-existence nor an existence statement.

\paragraph{Exact-rational barrier and budget certificates.}
We have also constructed an outward-safe rational enclosure for every barrier integral and its corresponding center-dependent budget. Write $F(\varphi)=[V(\varphi)+6]/\varphi^2$, so that $\sigma=\int_0^a\varphi\sqrt{2F(\varphi)}\,\dd\varphi$. The positive crossing $a$ is isolated by exact Sturm intervals. The interval $[0,a_-]$ is divided into 1200 rational subintervals; on each one, the exact Bernstein coefficients of $F$ give lower and upper bounds for $F$. Integer-square-root bounds at scale $10^{18}$ then enclose the integrand, and the short root-isolation tail $[a_-,a_+]$ is bounded separately. The budget is bounded from below by evaluating $V(\varphi_0)$ exactly at the displayed rational center value and rounding the square root downward. The comparison therefore uses a rational upper bound for $\sigma$ and a rational lower bound for the budget. For all 16 examples, the certified budget-minus-cost gap is strictly positive; the smallest certified lower gap is $0.093638782071656081$ (Family III, $v_0=0.05$). The full rational bounds
and a reproducible script are supplied in the computational supplement. The certificate applies to the displayed decimal inputs interpreted as exact rationals; it does not assert an error interval for the underlying unrounded numerical shooting data, and it certifies the comparison, not the existence of a bounce.

\begin{remark}[Candidate set for the sextic potentials]\label{rem:Cf}
The $\varphi^6$ coefficient of $V$ is $c_6=64v_0/\varphi_t^6-\Delta^2/(24\varphi_t^2)$. For the 14 listed parameter choices with $c_6>0$, the potential is bounded below. Moreover, the exact global Sturm analysis described in the field-rescaling discussion
below establishes that $\varphi_t$ is the global minimum for each of these 14 samples. Consequently, their candidate-center sets $\Ccal$ of Theorem~\ref{thm:general} are contained in $(a,\varphi_t)$: the endpoint $\varphi_t$ itself is excluded, since $V'(\varphi_t)=0$ and $\Ccal$ requires $V'\ne0$. This holds for Family~I, Family~III and Family~II with $v_0\ge2$; the global Sturm structure underlying it is recorded in the field-rescaling discussion below. For Family~II with $v_0=0.5$ and $1$, one has $c_6<0$: $V\to-\infty$ at large $|\varphi|$, and a numerical scan indicates that $\Ccal$ then also contains far-away centers beyond the barrier. That scan is numerical and is not used as a rigorous characterization of their full candidate sets. It does mean that for those two potentials, the necessary condition cannot be used as a non-existence test over $(a,\varphi_t)$ alone; the comparisons above remain valid at the reported center values.
\end{remark}

\paragraph{Non-monotone self-consistent test.}
Theorem~\ref{thm:general-selfconsistent} was evaluated for all 16 displayed sextic parameter/center pairs. The accompanying certificate uses exact rational polynomial arithmetic, Sturm isolation of the first positive crossing of $V+6$, Bernstein bounds for the inner primitive and outer integrand, and integer-square-root enclosures, with 1800 rational cells and enclosures at scale
$10^{24}$. The resulting certified ratios $\mathcal B_{\rm sc}^{(G)}/(4\,\delta H)$ lie in $[0.2932,0.8434]$ for Family I, $[0.8319,0.9058]$ for Family II and $[0.7550,0.9130]$ for Family III. The smallest certified budget-minus-cost gap is $0.027284737173278023$ (Family III, $v_0=0.05$). These are strict certificates for the displayed decimal inputs interpreted as exact rationals; they do not cover uncertainty boxes around the source data. All 16 samples pass the necessary condition, which is consistent with the reported bounces but does not prove their existence.

A variational construction in which $T_*$ is defined as a minimum over a field-space ball containing $\varphi_f=0$ is not used here: because $D(0)=0$ and $D$ is nonnegative near $0$, such a minimum is nonpositive and its minimal solution is identically zero. The Picard construction \eqref{eq:selfcons-picard}, which starts from $g=0$ and integrates outward, avoids this degeneracy.

\paragraph{Exact field-rescaling quenching factors.}
Corollary~\ref{cor:scaling} gives a second, all-center application of the one-sided $T_*$ bound. We apply it only to the 14 sextic samples with $c_6>0$, for which Remark~\ref{rem:Cf} establishes $\Ccal\subset(a,\varphi_t)$. For these samples, an exact Sturm calculation gives exactly three simple real roots of $V'$, namely $0$, one barrier maximum $m$ and $\varphi_t$; since the leading coefficient of $V'$ is positive, $V$ decreases on $(-\infty,0)$, increases on $(0,m)$, decreases on $(m,\varphi_t)$ and increases on $(\varphi_t,\infty)$. Thus, $\varphi_t$ is the global minimum, the unique positive crossing $a$ of $V=-6$ lies between $m$ and $\varphi_t$ and the ordering condition in Theorem~\ref{thm:general} excludes centers beyond $\varphi_t$. The candidate set
is therefore contained in $(a,\varphi_t)$. The two Family-II samples with $v_0=0.5,1$ are excluded from this all-center statement because their exact $c_6$ coefficients are $-58067/800$ and $-32467/800$, respectively.

For each eligible sample, we isolate rational numbers $a_-<a<a_+$ by 100 exact bisections. On $[0,a_-]$, divide the interval into $N=8000$ equal rational cells. The exact Sturm structure just described implies that $V+6$ has no interior minimum on this interval, so its minimum on each cell is attained at an endpoint. Starting from $T_0=0$, we form a monotone lower Euler sum using the cellwise endpoint minimum of $V+6$, a floor square root on the $10^{-40}$ rational grid and the increasing RHS of the $T_*$ equation. This gives a rigorously certified rational lower bound $T_{-,8000}\le T_*(a_-)\le T_*(a)$; since $\varphi_f=0$, displacements equal field values, so $g_a=a$. The endpoint budget is exact, $4(H_t-1)=\Delta\varphi_t^2/6=:B_t$, and it bounds $4\,\delta H$ from above for every admissible center. We therefore define the outward-rounded sufficient factor $\bar s:=\lceil B_t/T_{-,8000}\rceil_{10^{-12}}$, where the ceiling is taken at 12 decimal places; the values are listed in Table~\ref{tab:sextic-rescaling}. For every $s>\bar s$, the rescaling comparison gives
\[
T_*^{V_s}(sa)\ \ge\ sT_*^V(a)\ \ge\ sT_{-,8000}\ >\ B_t,
\]
and monotonicity in the displacement then excludes every center in the stretched candidate set $(sa,s\varphi_t)$. The result is a sufficient no-bounce statement for the stretched potentials $V_s(\varphi)=V(\varphi/s)$, not for the unscaled benchmark potentials: the thresholds quantify how much field-range stretching this particular obstruction needs to become decisive, and they are not optimal
critical values.

\begin{table}[t]
\centering
\caption{Exact-rational sufficient field-stretching factors for the 14 bounded-below sextic samples. For every $s$ strictly greater than the listed outward-rounded value, the rescaled potential $V_s(\varphi)=V(\varphi/s)$ has no regular bounce with the prescribed AdS endpoint. These are upper bounds on sufficient thresholds, not optimal critical values, and they say nothing about the unscaled potentials.}\label{tab:sextic-rescaling}
\begin{tabular}{ccc}
\toprule
Family & $v_0$ & $\bar s$ (upper bound)\\
\midrule
I & 1 & 1.267910480808\\
I & 2 & 1.302650895968\\
I & 5 & 1.425763246846\\
I & 10 & 1.731881920138\\
I & 20 & 3.741710784500\\
\midrule
II & 2 & 1.183255370211\\
II & 5 & 1.213628569015\\
II & 10 & 1.269689133947\\
\midrule
III & 0.05 & 1.165401798492\\
III & 0.1 & 1.186382036516\\
III & 0.2 & 1.232054361395\\
III & 0.3 & 1.283567952353\\
III & 0.4 & 1.342309456607\\
III & 0.5 & 1.410185938430\\
\bottomrule
\end{tabular}
\end{table}

The certificate is reproduced by \url{sextic/field\_rescaling\_thresholds.py}. The exact rational outputs are \url{sextic/field\_rescaling\_thresholds\_14\_exact\_8000.json} and \url{sextic/field\_rescaling\_thresholds\_14\_exact\_8000.csv}. A separate exact audit compares the 4000- and 8000-cell runs and checks all 14 strict inequalities.

\medskip
In summary: all 16 published samples pass both the plain and the self-consistent
integral tests, so no exclusion follows for them; the only non-existence statement
obtained here concerns the stretched potentials $V_s$, for the 14 bounded-below
samples and $s>\bar s$.

\section{A first-passage weighted condition}\label{sec:weighted}
The potential-only condition of Theorem~\ref{thm:general} does not retain information about the radial location at which a given field value is reached. A stronger necessary condition can be obtained by using this radial information, without assuming that the complete radial profile is globally monotone. Throughout this section, we work in the $\kappa=1$ convention; in the Ghosh normalization of Section~\ref{sec:sextic}, all RHSs below are multiplied by $2$, giving $4\,\delta H$. 

We consider a center value $\phi_0>\phif$ and impose the potential-sign condition
\begin{equation}
V'(\phi)<0\qquad (\phif<\phi<\phi_0).
\label{eq:monosign}
\end{equation}
For a nonconstant regular solution, this also forces $V'(\phi_0)<0$: continuity first gives $V'(\phi_0)\le0$, while equality would force the constant solution by the regular-center uniqueness lemma. The center expansion therefore gives $\phi(\xi)<\phi_0$ for sufficiently small positive $\xi$. Define the first-passage radius $\xi_*:=\inf\{\xi>0:\phi(\xi)=\phif\}$, with $\xi_*=\infty$ if the set is empty. On the maximal initial interval where $\phi\in(\phif,\phi_0)$, continuity gives $V'(\phi(\xi))<0$. The identity
\[
(\rho^3\phi')'=\rho^3V'(\phi),\qquad \rho^3\phi'\longrightarrow0\quad(\xi\to0),
\]
then implies $\rho^3(\xi)\phi'(\xi)<0$ throughout that interval. Consequently, the field cannot exit it through the upper endpoint $\phi_0$; its only possible finite exit is through $\phif$, at $\xi_*$. Thus, $\phi'<0$ on the entire first-passage segment $(0,\xi_*)$. If $\xi_*<\infty$, the subsequent trajectory may turn or leave the interval; if $\xi_*=\infty$, the trajectory remains in the
interval and approaches $\phif$. Neither possibility affects the lower bound obtained by integrating only over the first-passage segment.

The case $\phi_0<\phif$ follows by applying the same argument to the reflected field variable $\widetilde\phi=-\phi$ and
the reflected potential $\widetilde V(\widetilde\phi)=V(-\widetilde\phi)$. The corresponding first-passage criterion is therefore obtained from the formulas below by this field reflection.

\emph{Role.} Physically, the field rolls downhill from the center and the friction identity forbids it from turning back before it reaches $\phif$. This is what makes the test usable in Section \ref{sec:degree12}, where the sign of $V'$ is certified from the potential alone and nothing is assumed about the later profile.

Define $p=H_0/H_f$ and introduce the radial weight
\begin{equation}
J_p(\xi):=\int_0^\xi\left[\frac{\sinh(H_fs)}{\sinh(H_f\xi)}\right]^{3p}\dd s.
\label{eq:Jp}
\end{equation}

\begin{remark}[Origin of the weight $J_p$]\label{rem:Jp-origin}
The radial comparison rests on the operator $(\rho^3\phi')'=\rho^3V'$, whose solution kernel is the ratio $\rho(s)^3/\rho(\xi)^3$: the source radius $s$ enters through $\rho(s)^3$ and the observation radius $\xi$ through $\rho(\xi)^{-3}$. This ratio measures the radial geometric suppression between the source point and the observation point. The constraint and the energy identities give $H_f\le H(\xi)\le H_0$, and the logarithmic-derivative bound \eqref{eq:flogder} below then yields
\[
\frac{\rho(s)}{\rho(\xi)}\ge
\left[\frac{\sinh(H_fs)}{\sinh(H_f\xi)}\right]^{p},
\qquad p=\frac{H_0}{H_f}.
\]
Cubing this comparison, as the kernel requires, produces the power $3p$ in \eqref{eq:Jp}: one factor of $3$ from the 3D radial volume
element and the factor $p$ from the two-sided bound on the expansion rate. For $p=1$, the hyperbolic ratio is the one associated with a pure AdS scale factor $\rho(\xi)=\sinh(H\xi)/H$; for general $p$, it is the comparison kernel supplied by the actual geometry, not an assumption that the bounce geometry itself is pure AdS.

Positivity follows directly from the definition, while dominated convergence gives the asymptotic limit $J_p(\xi)\to(3pH_f)^{-1}$ as $\xi\to\infty$. Consequently, the accumulated weight $\int_0^\xi J_p(s)\,ds$ is strictly increasing. A further property needed below is that $J_p$ itself is increasing in $\xi$. This does not follow immediately from positivity or the asymptotic limit; it is established separately using the exponential bound \eqref{eq:Jp-increasing}. Weighting by the kernel allows the test to retain information about the friction accumulated along the trajectory, rather than only its total. This is what strengthens the unweighted bound without requiring any assumption on the profile beyond the first passage. The same kernel is what the rational certificates of
Section~\ref{sec:degree12} enclose cell by cell.
\end{remark}

For $\phi\in(\phif,\phi_0)$, let
\begin{align}
\mu(\phi)&:=\min_{u\in[\phi,\phi_0]}[-V'(u)],\\
L(\phi)&:=\int_\phi^{\phi_0}\frac{\dd u}{\sqrt{2[V(u)-V(\phi_0)]}},\\
G_p(z;\mu)&:=\mu\int_0^zJ_p(s)\dd s,\\
U(\phi)&:=G_p^{-1}\big(\phi_0-\phi;\mu(\phi)\big).
\label{eq:LU}
\end{align}
In $G_p(z;\mu)$, the symbol $\mu$ denotes a fixed positive parameter, later
evaluated at $\mu=\mu(\phi)$. The minimum in $\mu$ is taken over the whole
interval $[\phi,\phi_0]$ so that the bound $-V'\ge\mu(\phi)$ holds at every field
value already traversed; this is what gives $\mu(\phi(s))\ge\mu(\phi(\xi))$ for
$s\le\xi$ below. Here $V(u)-V(\phi_0)>0$ for $u\in(\phi,\phi_0)$ by the ordering
condition of Lemma~\ref{lem:ordering} applied to the candidate center $\phi_0$,
so the square root in $L$ is real; and since $V'(\phi_0)<0$, the integrand has at
most an integrable inverse-square-root singularity as $u\to\phi_0$, so $L(\phi)$
is finite. By the same lemma and the sign condition \eqref{eq:monosign},
$\mu(\phi)>0$ for every $\phi\in(\phif,\phi_0)$.

For each fixed $\mu>0$, the function $G_p(z;\mu)$ is continuous for $z\geq0$,
satisfies $G_p(0;\mu)=0$, and is strictly increasing because $J_p(z)>0$ for
$z>0$. Moreover $J_p(z)\to(3pH_f)^{-1}>0$ as $z\to\infty$, so
$G_p(z;\mu)\to\infty$. Thus the inverse in the first argument exists on
$[0,\infty)$; in particular $U(\phi)$ is well defined.

\emph{Role.} These four quantities are the measurable content of the test:
$\mu$ is the weakest downhill force over the range already traversed, $L$ the
frictionless travel radius and $U$ the friction-corrected upper radius. They
are exactly the objects bounded in rational arithmetic in
Section~\ref{sec:degree12}.

The geometric comparison needed here follows directly from the constraint.
Since $H_f\le H(\xi)\le H_0$ and $\rho'=\sqrt{1+H^2\rho^2}$, scalar comparison
gives
\[
\frac{\sinh(H_f\xi)}{H_f}\le\rho(\xi)\le\frac{\sinh(H_0\xi)}{H_0}.
\]
Moreover, the lower comparison for $\rho$ gives
\[
f(\xi)^2=H(\xi)^2+\rho(\xi)^{-2}
\le H_0^2+H_f^2\,\operatorname{csch}^2(H_f\xi)
\le H_0^2\,\coth^2(H_f\xi),
\]
so $f(\xi)\le H_0\coth(H_f\xi)$. Integrating $f=(\log\rho)'$ between $s$ and
$\xi$ therefore yields
\begin{equation}
\frac{\rho(s)}{\rho(\xi)}\ge
\left[\frac{\sinh(H_fs)}{\sinh(H_f\xi)}\right]^{H_0/H_f},
\qquad 0\le s\le\xi.
\label{eq:flogder}
\end{equation}

On the first-passage segment, using $(\rho^3\phi')'=\rho^3V'(\phi)$, the sign
condition and the definition of $\mu$, we obtain
\begin{equation}
-\phi'(\xi)=\rho(\xi)^{-3}\int_0^\xi\rho(s)^3[-V'(\phi(s))]\dd s
\ge\mu(\phi(\xi))J_p(\xi).
\label{eq:velocitylower}
\end{equation}
The lower bound has two ingredients: the potential factor
$-V'(\phi(s))\ge\mu(\phi(\xi))$ and the geometric lower bound on
$\rho(s)/\rho(\xi)$ just derived.

The function $J_p$ is increasing: differentiating under the integral gives
$J_p'=1-3pH_f\coth(H_f\xi)J_p$, while
\begin{equation}
J_p(\xi)<\int_0^\xi e^{-3pH_f\coth(H_f\xi)(\xi-s)}\dd s
<\frac{\tanh(H_f\xi)}{3pH_f},
\label{eq:Jp-increasing}
\end{equation}
so $J_p'(\xi)>0$ (The exponential bound is the tangent-line estimate for the
concave function $\log\sinh$:
$\log[\sinh(H_fs)/\sinh(H_f\xi)]\le-H_f\coth(H_f\xi)(\xi-s)$).

We can now bound the first-passage radius from both sides. Let $\xi(\phi)$
denote the unique radius on the first-passage segment at which the field takes
the value $\phi$. The energy bound $E(\xi)\le E(0)=-V(\phi_0)$ gives
$-\phi'(\xi)\le\sqrt{2[V(\phi(\xi))-V(\phi_0)]}$;
this is the reverse of \eqref{eq:pointwise}, which refers to the asymptotic end
rather than to the center. Changing variables from $\xi$ to $\phi$ and
integrating from $\phi_0$ to $\phi$ therefore yields $\xi(\phi)\ge L(\phi)$.

For the upper bound, take $0\le s\le\xi$ on the first-passage segment. Since the
field is decreasing there, $\phi(s)\ge\phi(\xi)$ and hence
$[\phi(s),\phi_0]\subseteq[\phi(\xi),\phi_0]$, so
$\mu(\phi(s))\ge\mu(\phi(\xi))$. Using this, the monotonicity of $J_p$ and
\eqref{eq:velocitylower},
\begin{equation}
\phi_0-\phi(\xi)=\int_0^\xi[-\phi'(s)]\dd s
\ge\mu(\phi(\xi))\int_0^\xi J_p(s)\dd s
=G_p\big(\xi;\mu(\phi(\xi))\big).
\label{eq:phi-Gp-bound}
\end{equation}
Since $G_p$ is increasing, this gives $\xi(\phi)\le U(\phi)$. Thus the
first-passage radius obeys the two-sided estimate
\begin{equation}
L(\phi)\le\xi(\phi)\le U(\phi).
\label{eq:firstpassage-radius-bounds}
\end{equation}

\emph{Role.} The true radius is sandwiched between a frictionless estimate and
a friction-corrected one. This sandwich is what converts a field-space integral
into a bound on the radial weight, and it is why the certificates of
Section~\ref{sec:degree12} need only potential data, never the radial profile.

Since $2-\tanh(H_0\xi)$ decreases with $\xi$, changing variables from $\xi$ to
the field value on the first-passage segment gives
\begin{equation}
\int_0^{\xi_*}[2-\tanh(H_0\xi)]\phi'^2\dd\xi
=\int_{\phif}^{\phi_0}[2-\tanh(H_0\xi(\phi))](-\phi')\dd\phi
\geq\Bmon(\phi_0).
\label{eq:Bmon-lower-bound}
\end{equation}
More precisely, this change of variables is first made on compact subintervals
of $(0,\xi_*)$, where $\phi'<0$ and the inverse $\xi(\phi)$ is continuously
differentiable. If $\xi_*=\infty$, the endpoint integral is then obtained by
taking an increasing limit of these compact intervals; the nonnegative
integrand permits the corresponding improper-integral (monotone-limit) passage.
The same argument applies as $\xi\uparrow\xi_*$ when $\xi_*<\infty$. Since the
integrand is nonnegative, the same lower bound holds for the full radial
integral. Here
\begin{equation}
\Bmon(\phi_0):=\int_{\phif}^{\phi_0}
[2-\tanh(H_0U(\phi))]\,\mu(\phi)J_p(L(\phi))\dd\phi.
\label{eq:Bmon}
\end{equation}

For completeness, the weighted upper bound is obtained as follows. From
$H'=-\frac{f}{2H}\phi'^2$, we have $\phi'^2=-2(H/f)H'$.
The comparison $\rho(\xi)\le H_0^{-1}\sinh(H_0\xi)$, obtained from
$\rho'=\sqrt{1+H^2\rho^2}$ and $H\le H_0$, implies
$\rho H\le\rho H_0\le\sinh(H_0\xi)$, hence
\[
\frac{H}{f}=\frac{1}{\sqrt{1+(\rho H)^{-2}}}
\le\frac{1}{\sqrt{1+\operatorname{csch}^2(H_0\xi)}}=\tanh(H_0\xi).
\]
With $t=\tanh(H_0\xi)\in[0,1)$, one has $(2-t)t=1-(1-t)^2<1$. Therefore
\begin{align}
\int_0^\infty[2-\tanh(H_0\xi)]\phi'^2\dd\xi
=2\int_0^\infty[2-t]\frac{H}{f}(-H')\dd\xi\notag & \le 2\int_0^\infty(2-t)t(-H')\dd\xi\notag \\
&<2\int_0^\infty(-H')\dd\xi=2\,\delta H.
\label{eq:weightedupper}
\end{align}
We therefore obtain the following necessary condition.

\begin{proposition}[First-passage weighted test]\label{prop:weighted}
Any regular bounce with $\phi_0>\phif$ and satisfying \eqref{eq:monosign} must obey
\begin{equation}
\Bmon(\phi_0)<2\,\delta H.
\label{eq:weightedcriterion}
\end{equation}
In the normalization of Ghosh et al. \cite{Ghosh2021}, the RHS is $4\,\delta H$.
\end{proposition}

\emph{Role.} The friction-weighted cost of the first passage must still fit inside the gravitational budget. Applied to the four degree-twelve samples of Section~\ref{sec:degree12} with 2000 rational cells, the condition is not violated for any of them.

\begin{remark}
Proposition~\ref{prop:weighted} is not a replacement for Theorem~\ref{thm:general}. Its applicability requires the sign condition
$V'<0$ only on the field interval between the center and the asymptotic extremum. The solution equation itself supplies the required monotonicity on the first-passage segment; no assumption about the later radial profile is needed. A trajectory may turn after its first arrival at $\phif$, but the lower bound already follows from the initial segment.
\end{remark}

\subsection*{A sharper bound on $J_p$ and the $\coth$-weighted test}
\begin{lemma}[Sharper bound on $J_p$]\label{lem:Jsharp}
For $\xi>0$ and $p>0$, $J_p(\xi)\le\xi/(1+3p)$. Consequently, $G_p(z;\mu)\le\mu z^2/[2(1+3p)]$ and $U(\phi)\ge\sqrt{2(1+3p)(\phi_0-\phi)/\mu(\phi)}$.
\end{lemma}

\begin{proof}
Since $x\mapsto\sinh x/x$ is increasing, $\sinh(H_fs)/\sinh(H_f\xi)\le s/\xi$ for $0<s\le\xi$. Hence $J_p(\xi)\le\int_0^\xi(s/\xi)^{3p}\dd s=\xi/(3p+1)$. The statements on $G_p$ and $U$ follow by integration and inversion.
\end{proof}

\emph{Role.} At small radius, the kernel grows linearly, which turns the implicit bound on $U$ into an explicit algebraic one. This is the bound used in the first cell of the $\coth$ certificate of Section~\ref{sec:degree12}, where the weight $\coth(H_0U)$ diverges and a closed-form estimate is needed.

\begin{proposition}[$\coth$-weighted first-passage test]\label{prop:coth}
Under the hypotheses of Proposition~\ref{prop:weighted}, every regular bounce
satisfies
\begin{equation}
\quad\Bcoth(\phi_0):=\int_{\phif}^{\phi_0}\coth\big(H_0U(\phi)\big)
\,\mu(\phi)J_p(L(\phi))\dd\phi\;<\;2\,\delta H,
\label{eq:cothcriterion}
\end{equation}
and $\Bcoth\ge\Bmon$, so \eqref{eq:cothcriterion} is at least as strong as \eqref{eq:weightedcriterion}. In the normalization of Ghosh et al.\ the RHS is $4\,\delta H$.
\end{proposition}

\begin{proof}
From $H\rho\le\sinh(H_0\xi)$, we get $H/f<\tanh(H_0\xi)$, hence $\coth(H_0\xi)\,H/f<1$. Here the inequality $H\rho\le\sinh(H_0\xi)$ is strict for $\xi>0$ on a nonconstant solution: $H$ is strictly decreasing, since $H'=-f\phi'^2/(2H)\le0$ with $\phi'$ not identically zero on any interval, so $H(\xi)<H_0$ for $\xi>0$. With $\phi'^2=-2(H/f)H'$,
\begin{equation}
\int_0^\infty\coth(H_0\xi)\,\phi'^2\dd\xi
=2\int_0^\infty\coth(H_0\xi)\frac{H}{f}(-H')\dd\xi
<2\int_0^\infty(-H')\dd\xi=2\,\delta H.
\label{eq:coth-upper-bound-proof}
\end{equation}
The integrand is integrable at $\xi=0$ because $\phi'=O(\xi)$ while $\coth(H_0\xi)=O(1/\xi)$. For the lower bound, $\coth$ is decreasing and $\xi(\phi)\le U(\phi)$ on the first-passage segment, so $\coth(H_0\xi(\phi))\ge\coth(H_0U(\phi))$; combining this with
$-\phi'(\xi)\ge\mu(\phi(\xi))J_p(\xi)$, with $\xi(\phi)\ge L(\phi)$ and with the monotonicity of $J_p$, the remaining steps are those leading to \eqref{eq:Bmon}. Finally, $\coth t+\tanh t\ge2$ by the arithmetic--geometric mean inequality, since $\coth t\,\tanh t=1$; hence $\coth t\ge2-\tanh t$ and $\Bcoth\ge\Bmon$.
\end{proof}

\emph{Role.} The sharper weight uses $H/f<\tanh(H_0\xi)$ directly instead of the weaker $(2-t)t<1$, and $\coth\ge2-\tanh$ makes the test stronger. It is the functional certified in Section~\ref{sec:degree12}, both at the nominal inputs and over the $32$ sub-boxes of the rounding box, with certified gaps $3.8$, $3.5$, $2.2$ and $2.1$ times larger than those of $\Bmon$.

\section{Application III: degree-twelve examples and exact certificates}\label{sec:degree12}
We apply Proposition~\ref{prop:weighted} to the four degree-twelve examples in Table~3 of Ghosh et al.~\cite{Ghosh2021}, whose potential is specified in the construction of \cite{Kiritsis2017}. All calculations in this section use the normalization of \cite{Ghosh2021,Kiritsis2017}, with $V_f=V(\varphi_2)$ and
\[
H_f=\sqrt{-V(\varphi_2)/6},\qquad H_0=\sqrt{-V(\varphi_0)/6},\qquad p=H_0/H_f.
\]
It is related to the normalization of Sections~\ref{sec:setup}--\ref{sec:weighted} by $\phi=\varphi/\sqrt2$ and $\widehat V(\phi)=V(\sqrt2\phi)/2$. Accordingly, the weighted inequality in the present variables has the RHS $4\,\delta H$, not $2\,\delta H$. In their normalization,
\begin{equation}
V'(\varphi)=-\varphi\prod_{i=1}^4(\varphi^2-\varphi_i^2)
\left(\varphi^2-\frac{q}{\prod_{i=1}^4\varphi_i^2}\right),
\qquad V(\varphi)=-6+\int_0^\varphi V'(x)\dd x.
\label{eq:degree12potential}
\end{equation}
The parameter $q=V''(0)$ is reconstructed from the tabulated $\Delta(\varphi_2)$ using
\begin{equation}
\Delta(\varphi_2)=\frac32\left[1+\sqrt{1+\frac83\frac{V''(\varphi_2)}{|V(\varphi_2)|}}\right].
\label{eq:Delta2}
\end{equation}
The four inputs are

\begin{center}\small
\begin{tabular}{c|rrrr|r|r}
\toprule
Sample & $\varphi_1$ & $\varphi_2$ & $\varphi_3$ & $\varphi_4$ & $\Delta(\varphi_2)$ & $\varphi_0$\\
\midrule
1&0.74&0.81&1.75&2.80&1.83&0.9214\\
2&0.74&0.81&1.75&2.80&1.86&0.9296\\
3&0.79&0.85&1.75&2.66&2.10&1.0464\\
4&0.79&0.85&1.75&2.66&2.11&1.0521\\
\bottomrule
\end{tabular}
\end{center}

Here $\varphi_f=\varphi_2$ is an AdS local maximum (as explicitly stated in Section~4.4 of \cite{Ghosh2021}) and $\varphi_0$ is the regular-center field value. Thus, these examples test the theorem at a maximum, not at a local-minimum false vacuum. This is allowed by our assumptions, which require an AdS extremum but do not require positive curvature $V''(\varphi_f)$. Treating the displayed decimal inputs as exact rationals makes the matching equation linear in $q$ after squaring; because $\Delta(\varphi_2)>3/2$ and $V(\varphi_2)<0$, the positive square-root branch in the matching relation is unambiguous. This gives exact rational values of $q$. They are, respectively,
\begin{align*}
q_1&=-1488430059976939857670548738848507931/663824700947916077530550000000000000,\\
q_2&=-608228708421951769687879453067889/282113943951204740450000000000000,\\
q_3&=-3046426858157717675628979017313/1359173361535715136000000000000,\\
q_4&=-419879816460683476608580436805119/193362794375830450368000000000000.
\end{align*}
For each sample, $q<0$ and the ordering is $\varphi_2<\varphi_0<\varphi_3<\varphi_4$. An exact Bernstein-basis certificate for the degree-ten polynomial $V''(\varphi_2+(\varphi_0-\varphi_2)t)$ shows that all eleven Bernstein coefficients are negative. Their numerical ranges (the underlying coefficients are exact rationals) are

\begin{center}\small
\begin{tabular}{c|cc}
\toprule
Sample & Minimum coefficient & Maximum coefficient\\
\midrule
1&$-15.9185708671$&$-2.2545796041$\\
2&$-17.1981246163$&$-2.2299749674$\\
3&$-31.9892535058$&$-2.0121190472$\\
4&$-33.1334909068$&$-1.9969924998$\\
\bottomrule
\end{tabular}
\end{center}
Therefore
\begin{equation}
V''(\varphi)<0\quad\text{for all }\varphi\in[\varphi_2,\varphi_0],
\label{eq:Vppnegative}
\end{equation}
with no mesh assumption. Since $V'(\varphi_2)=0$, it follows that $V'<0$ on the open interval and that $\mu(\varphi)=-V'(\varphi)$ exactly. This proves the potential-sign hypothesis for the first-passage weighted test. Together with the first-passage argument in Section~\ref{sec:weighted}, it is sufficient for applying the weighted lower bound to any regular solution with these center and asymptotic field values, even if its later radial profile is non-monotone.

For clarity, the functional evaluated numerically and enclosed below is the Ghosh-normalized version
\begin{equation}
\mathcal B_{\rm mon}^{(G)}=\int_{\varphi_2}^{\varphi_0}
[2-\tanh(H_0U(\varphi))]\,\mu(\varphi)J_p(L(\varphi))\dd\varphi.
\label{eq:Bmon-G}
\end{equation}
with $\mu,L,U,J_p$ defined as in Section~\ref{sec:weighted} but using $V(\varphi)$ and the Ghosh scalar variable.

Throughout this section, the certified cost and budget bounds are quoted at the full precision of the exact-rational certificate outputs, while the outward-rounded box and double-precision diagnostic values in the later tables are given to fewer digits; full-precision rational records are supplied in the computational archive.

The functional $\mathcal B_{\rm mon}^{(G)}$ was then bounded above by a rational cellwise sum with 2000 cells. The calculation uses concavity of the transformed potential difference, outward rational enclosures for square roots and a positive Taylor-polynomial lower bound for the hyperbolic tangent. The resulting upper bounds and independently certified lower bounds on the gravitational budgets are:
\begin{center}\small
\begin{tabular}{c|ccc}
\toprule
Sample & $\mathcal B_{\rm mon}^{(G)}$ upper & $4\,\delta H$ lower & certified gap\\
\midrule
1&0.01001064219169505412&0.01203528710275904169&0.00202464491106398758\\
2&0.01184240736770350379&0.01452545421386741069&0.00268304684616390690\\
3&0.04077662178991423440&0.05918076637408721859&0.01840414458417298420\\
4&0.04377808951263765806&0.06419872725395824740&0.02042063774132058934\\
\bottomrule
\end{tabular}
\end{center}
Every certified gap is positive: the certified upper bound on $\mathcal B_{\rm mon}^{(G)}$ lies below the certified lower bound on $4\,\delta H$. Therefore, the first-passage weighted necessary condition is not violated for any of the four samples. This application does not require knowledge of the complete radial profiles: the exact sign certificate forces monotonicity up to the first arrival at $\varphi_2$, which is all the lower-bound argument uses. The result still does not prove existence. The certificate is exact rational arithmetic for the displayed decimal input data; it is not a claim that the tabulated decimals in the source are exact representations of some unknown underlying parameters.

\paragraph{The $\coth$-weighted certificate.}
Using Proposition~\ref{prop:coth} and Lemma~\ref{lem:Jsharp}, the functional $\Bcoth^{(G)}$ was bounded above in rational arithmetic with 2000 cells. On a cell $[w_j,w_{j+1}]$ in the variable $w=\varphi_0-\varphi$, with total field-space width $\mathcal W=\varphi_0-\varphi_2$: $\mu\le\mu(w_j)$ ($\mu$ decreases in $w$ because $V''<0$); $L(w)\le L(w_{j+1})$ from chord lower bounds on the concave difference $V(\varphi_0-w)-V(\varphi_0)=D_{\rm c}(w)$; $J_p(L)\le\min\{L/(1+3p_-),\,1/(3H_-),\,(1-e^{-3H_+L})/(3H_-)\}$ with $p_-=H_{0,-}/H_{f,+}$ built from outward enclosures of $H_f,H_0$; and  $U(w)\ge U_-(w_j)$, the larger of the lower bounds from Lemma~\ref{lem:Jsharp}, from $J_p\le1/(3H_0)$, and from the quartic Taylor bound $\int_0^zJ_p\le z^2/2-H_0z^3/2+3H_0^2z^4/8$ (evaluated at both endpoints of the $H_0$ enclosure). The weight $\coth(H_0U)$ is bounded by $(P_{12}+1)/(P_{12}-1)$, where $P_{12}$ is the order-12 Taylor polynomial of $e^{2H_{0,-}U_-}$. In the first cell, $\coth y\le1+1/y$ is used with $U\ge\sqrt{2(1+3p_-)w/M}$, $M=-V'(\varphi_0)$ and $L\le\sqrt{2\mathcal W/D_{\rm c}(\mathcal W)}\,\sqrt w$, which integrates in closed form.
\begin{center}\small
\begin{tabular}{c|ccc}
\toprule
Sample & $\Bcoth^{(G)}$ upper & $4\,\delta H$ lower & certified gap\\
\midrule
1&0.004244949343675292&0.012035287102759041&0.007790337759083750\\
2&0.005065210877758334&0.014525454213867410&0.009460243336109076\\
3&0.018938260841799469&0.059180766374087218&0.040242505532287749\\
4&0.020436815032771039&0.064198727253958247&0.043761912221187207\\
\bottomrule
\end{tabular}
\end{center}
The certified gaps are $3.8$, $3.5$, $2.2$ and $2.1$ times larger than those for $\Bmon$. Double-precision evaluation of $\Bcoth^{(G)}$ gives $0.00411$, $0.00491$, $0.01851$, $0.01998$, so the rational enclosure overestimates the functional by only about $3\%$.

\paragraph{Tightness and robustness (numerical diagnostics).}
Integrating the full Einstein--scalar system from the tabulated centers (double precision), the field converges to $\varphi_2$. For samples 1--4, the ratios are
\[
\frac{\int_0^\infty\varphi'^2\dd\xi}{4\, \delta H}
=(0.54,\,0.53,\,0.43,\,0.43).
\]
Thus, Theorem~\ref{thm:general} is within a factor $\simeq2$ of saturation for the reported solutions. The ratio $\Bcoth^{(G)}/(4\,\delta H)$ is $0.342,\,0.338,\,0.313,\,0.311$ at the nominal inputs.

To probe the rounding of the source table, each sample was evaluated at all $2^6$ corners and $1500$ random points of the box
$\varphi_i\pm0.005$, $\Delta\pm0.005$, $\varphi_0\pm0.00005$ (with $q$ re-solved from \eqref{eq:Delta2}). In every case, $V_f<0$, $V(\varphi_0)<V_f$ and $V''<0$ on $[\varphi_2,\varphi_0]$ held; the ratio stayed within $[0.336,0.347]$, $[0.333,0.344]$,
$[0.308,0.317]$ and $[0.307,0.315]$. A rigorous version of this scan was then carried out using the script \url{degree12/degree12_box_certificate.py}. For each sample, the 6D box was covered by $32$ sub-boxes (bisection depth~5). On each sub-box, the reconstructed parameter $u=q/\prod_i\varphi_i^2$ and $V(\varphi_0)$ were enclosed by outward-rounded mean-value forms (forward-mode interval gradients); $V'$ and $V''$ were evaluated in factored form $V'=x(u-x^2)\prod_i(x^2-\varphi_i^2)$ in interval arithmetic. The inequality $V''<0$ on $[\varphi_{2,-},\varphi_{0,+}]$ was proved by bisection. The quantity $D_{\rm c}(w)=V(\varphi_0-w)-V(\varphi_0)$ was bounded below by a rectangle sum of $\mu$ (valid because $-V'$ is increasing), and the
remaining $\coth$ enclosure was repeated with $300$ cells, together with an explicit tail estimate for $w\in[\mathcal W_-,\mathcal W_+]$.
The result is that for \emph{every} point of the box $\varphi_i\pm0.005$, $\Delta\pm0.005$, $\varphi_0\pm0.00005$,

\begin{center}\small
\begin{tabular}{c|cc}
\toprule
Sample & $\sup\Bcoth^{(G)}/[4\,\delta H]\le$ & minimal certified gap $\ge$\\
\midrule
1&0.4805&0.00503\\
2&0.4746&0.00619\\
3&0.4890&0.02640\\
4&0.4867&0.02884\\
\bottomrule
\end{tabular}
\end{center}
so the first-passage obstruction is absent over the whole rounding box, not only at the nominal decimals. The box treats the six entries as independent and is therefore a superset of the true parameter set; the shooting relation tying $\varphi_0$ to the other parameters is not used.

\paragraph{Independent Boucher-branch diagnostic for the degree-twelve examples.}
The vanishing of the new barrier functional at these local-maximum endpoints does not prevent an independent numerical integration of the Boucher equation. Here $W$ denotes the fake superpotential in the Ghosh normalization, related to $\widetilde H$ of Section~\ref{sec:general} by $\widetilde H(\phi)=W(\sqrt2\,\phi)$. Starting at $\varphi_f=\varphi_2$, the two local branches are initialized with $W''(\varphi_f)=H_f\Delta_\pm/4$ in the Ghosh normalization and integrated until the radicand $V+6W^2$ first vanishes. For the four samples, the resulting double-precision breakdown points are:

\begin{center}\small
\begin{tabular}{c|ccc}
\toprule
Sample & breakdown, branch $\Delta_+$ & breakdown, branch $\Delta_-$ & reported center $\varphi_0$\\
\midrule
1&0.8530&0.8148&0.9214\\
2&0.8557&0.8139&0.9296\\
3&0.9165&0.8764&1.0464\\
4&0.9177&0.8750&1.0521\\
\bottomrule
\end{tabular}
\end{center}
In all eight cases, the numerical breakdown precedes the reported center. This is an independent diagnostic of the fake-superpotential equation, not a consequence of Theorem~\ref{thm:general-selfconsistent}. It is not interval-certified and does not by itself prove existence of a bounce; the relation to the reported solutions requires the branch choice and asymptotic falloff assumptions to be checked for each solution.

\paragraph{Conditional asymptotic comparison.}
There is also a useful way to relate these numerical branch data to the last-passage estimate, but it requires an additional boundary assumption and is not used in the certified results. At an AdS maximum, $V-V_f<0$ immediately along the path, so the positive-part initial-value problem for $T_*$ can remain identically zero and the non-monotone self-consistent test is vacuous. Suppose instead that the solution approaches the maximum from the right with a pure leading mode,
\[
\phi-\phi_f\sim A e^{-\Delta H_f\xi},\qquad
\phi'\sim-\Delta H_f(\phi-\phi_f),\qquad A>0,
\]
where $\Delta$ is one of the admissible exponents $\Delta_\pm$. Then,
\[
T(\xi)=\int_\xi^\infty\phi'^2\,\dd s
\sim\frac12\Delta H_f(\phi-\phi_f)^2.
\]
This is the leading behavior of $T=2(\widetilde H_\Delta-H_f)$ for the corresponding local Boucher branch, whose curvature is $\widetilde H_\Delta''(\phi_f)=\Delta H_f/2$ in the normalization of Sections~\ref{sec:setup}--\ref{sec:weighted}. If the integral comparison is initialized with this pinned asymptotic behavior and the relevant radicand is positive for $g>0$, the same monotone comparison gives $T\ge2(\widetilde H_\Delta-H_f)$ up to the first breakdown. This suggests that the selected Boucher branch must fail no later than the center. The statement is conditional: the pure-mode approach, branch selection and comparison from the asymptotic endpoint are not established by the general theorem here. The tabulated breakdown points remain double-precision diagnostics, not interval certificates; an interval enclosure of the Boucher initial-value problem would be needed for a rigorous numerical claim.

\section{Benchmark against a numerical existence window}\label{sec:benchmark}
Wong et al.~\cite{Existence2017} study the potential
\begin{equation}
V(\phi)=V_{\rm top}+\beta H_{\rm top}^2\nu^2\left[-\frac12x^2-\frac b3x^3+\frac14x^4\right],
\qquad x=\frac{\phi}{\nu},
\label{eq:wongbase}
\end{equation}
with $b=0.25$ and $\varepsilon=\sqrt{\kappa\nu^2/3}=0.23$, where $\beta$ is the barrier curvature and $V_{\rm top}>0$ (we use $\varepsilon$ here to distinguish this family parameter from the vacuum-energy splitting $\epsilon=V_f-V_t$ of Corollary~\ref{cor:cdl}). For $\beta>104.74$, both minima are AdS. They find numerically that the single-bounce solution starting near the true vacuum and ending at the false AdS vacuum ceases to exist at the vanishing point $\beta_*=112.4$ (their Table~1, $n=1$), with the center value approaching $\phi_t$ as $\beta\to\beta_*$. In our normalization ($\kappa=1$, $H_{\rm top}=1$), this becomes
\[
V=3[1+\beta\varepsilon^2B(x)],
\qquad
B(x)=-\frac12x^2-\frac b3x^3+\frac14x^4,
\qquad
\nu=\sqrt{3}\,\varepsilon.
\]
The false and true minima lie at $x_f=(b-\sqrt{b^2+4})/2$ and $x_t=(b+\sqrt{b^2+4})/2$. Since the potential is bounded below, the admissible-center interval is $\mathcal{C}_f=(a,\phi_t)$, where $a$ is the first crossing of $V=V_f$ between the true minimum and the barrier, as in Section~\ref{sec:quartic}.

As a check of this transcription, direct shooting gives solutions with $\phi_t-\phi_0\simeq3.6\times10^{-12},\,2.0\times10^{-12},\,1.2\times10^{-12}$ at $\beta=104.9,\,105.5,\,106$, respectively.  These differences decrease with increasing $\beta$, consistently with the trend reported by them, who quote $\phi_t-\phi_0\simeq3.7\times10^{-21}$ at $\beta=112$. These shooting values are numerical diagnostics, not interval-certified estimates.

The explicit self-consistent functional $\mathcal{B}_{\rm sc}$ of Theorem~\ref{thm:general-selfconsistent} was evaluated by cumulative Simpson quadrature. The following ratios of the field-space cost to the gravitational budget are computed at the limiting true-vacuum center $\phi_0\to\phi_t$ and shown in Table~\ref{tab:wong-ratios}.

\begin{table}[ht]
\centering\small
\caption{Ratios of the field-space cost to the gravitational budget $2\,\delta H_t$ for the Wong benchmark, evaluated at the limiting center $\phi_0\to\phi_t$. The plain test crosses unity only near $\beta\simeq178.6$. These are double-precision diagnostics, not rigorous certificates.}
\label{tab:wong-ratios}
\begin{tabular}{c|rrrrrrrr}
\toprule
$\beta$ & 106 & 110 & 112.4 & 115 & 118 & 120 & 130 & 150\\
\midrule
plain, $\sigma/2\,\delta H_t$ & 0.601 & 0.672 & 0.701 & 0.728 & 0.754 & 0.770 & 0.834 & 0.921\\
$\mathcal{B}_{\rm sc}/2\,\delta H_t$ & 0.712 & 0.841 & 0.896 & 0.947 & 1.000 & 1.031 & 1.165 & 1.359\\
\bottomrule
\end{tabular}
\end{table}

\begin{figure}[t]
\centering
\includegraphics[width=\textwidth]{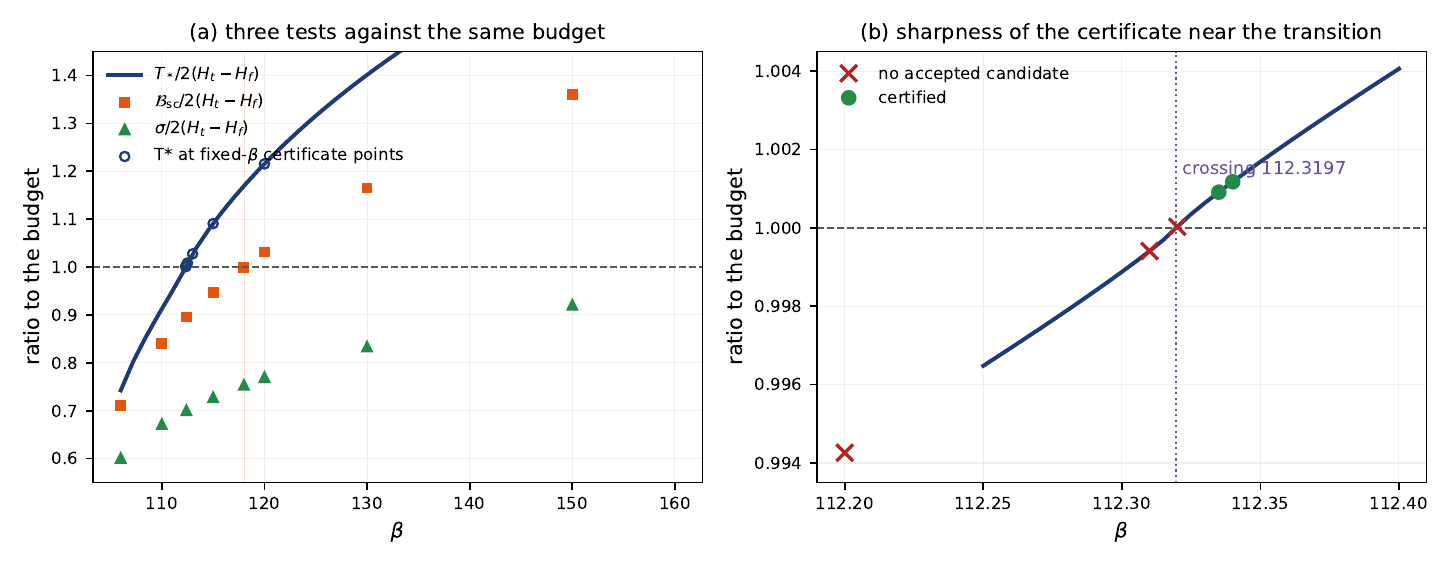}
\caption{Ratios of the field-space cost to the gravitational budget $2\,\delta H_t$ for the Wong benchmark, evaluated at the limiting center $\phi_0\to\phi_t$. (a) The plain barrier cost $\sigma$, the explicit self-consistent cost $\mathcal{B}_{\rm sc}$ and the implicit $T_*$. Open circles mark plotted values among the discrete fixed-$\beta$ exact-rational exclusions, and the shaded band is the rigorously certified continuous interval $118.0261\leq\beta\leq118.1$ for $\mathcal{B}_{\rm sc}$. The plain test crosses unity only near $\beta\simeq178.6$, outside the displayed range. (b) The $T_*$ ratio near the numerically inferred transition. The prescribed degree-$28$ candidate search does not produce an accepted certificate at $\beta=112.31$ and $112.32$, whereas it does produce accepted certificates at $\beta=112.335$ and $112.34$ (Table~\ref{tab:wong-sharp}). The plotted curves and point values are double-precision diagnostics. The shaded band in panel (a) represents a rigorous continuous-interval certificate, while the fixed-$\beta$ certificate statuses in panel (b) are exact rational results. The failed candidate searches in panel (b) are protocol-dependent diagnostics, not non-existence statements.}
\label{fig:wong}
\end{figure}

These ratios, together with the implicit $T_*$ curve, are plotted in Figure \ref{fig:wong}.

\paragraph{Additional exact-rational certificates at fixed $\beta$.}
A second, logically independent certificate construction uses a rational polynomial subsolution to the one-sided $T_*$ equation and exact rational inequalities on $800$ field-space cells. It excludes every admissible center at each of the nine parameter values
\[
\beta\in\{112.33,\,112.35,\,112.4,\,112.5,\,113,\,115,\,120,\,150,\,200\}.
\]
For each value, the candidate is generated by the numerical auxiliary-ODE and Chebyshev-fitting routine \url{wong/wong\_boucher\_certificate.py}, then rationalized; the acceptance tests themselves are exact. The JSON file \url{wong/wong\_boucher\_fixed\_beta\_certificates.json} stores the complete rational coefficient list of each candidate in the centered monomial basis
\[
W(x)=\sum_j q_j(x-c)^j,
\qquad c=(x_s+x_e)/2,
\]
together with $c$, the rational interval endpoints, the start bound, the cell count and the worst residual. The exact-integer verifier \url{AUDIT\_RUN\_LOGS/wong\_fullcell\_integer\_exact.py} checks all $800$ cell inequalities for every candidate ($9\times800=7200$ cell checks in total), as well as positivity of $W$, the analytic start bound and the strict endpoint inequality $W(x_t)>H_t$. Thus, the stored rational polynomials are independently reproducible certificate objects, not merely summary records.

The numerical candidate-generation step is not itself claimed as a rigorous proof; the exact rational acceptance checks provide the certificates. These are nine separate fixed-parameter exclusion statements, not a proof of exclusion at the parameter values between them. The direct-shooting estimate near $112.31969$ remains a double-precision diagnostic. Its juxtaposition with the first certified point, $\beta=112.33$, is a close numerical comparison, not a rigorous bracket for the exact transition, because the lower-side existence statement has not been interval-certified.

\paragraph{Negative-control test of the polynomial certificate.}
A certificate construction should also be tested where its acceptance conditions are not met. We therefore applied the same rational-polynomial candidate construction with a fixed degree-$28$, $800$-cell protocol and a common margin parameter $\eta=3\times10^{-4}$ at five nearby values of $\beta$. The exact rational lower bound on the cell residual
$R_{\rm cell}=V+3W^2-\frac{2}{3\varepsilon^2}W_x^2$ is recorded for the first failing cell when no certificate is accepted, and as the worst-cell bound when all cells pass. At $\beta=112.20$, the residual lower bound is negative; at $\beta=112.31$ and $112.32$, it is positive but falls short of the required $\eta/2$; at $\beta=112.335$ and $\beta=112.34$, all $800$ cell checks pass. The complete rational records and the reproducing script are included in the computational supplement and the results are summarized in Table~\ref{tab:wong-sharp}.

A failed search is a statement only about this specified polynomial construction, degree, cell partition and margin. It is not a proof that the necessary condition is satisfied, and it says nothing about the existence of a bounce. The independent double-precision integration of equation \eqref{eq:selfcons} gives a ratio crossing near $\beta=112.3197$:
\[
\frac{T_*(G_0)}{2\,\delta H_t}=1.000001
\quad\text{at }\beta\simeq112.3197,
\]
with values $1.000027$ at $\beta=112.32$ and $1.000911$ at $\beta=112.335$. These are diagnostics, not interval-certified transition bounds. They show that the first successful certificate at $\beta=112.335$ lies close to the numerically estimated crossing, while the failed test at $\beta=112.32$ is consistent with the very small relative violation, of order $10^{-5}$, compared with the prescribed margin of order $10^{-4}$. The direct-shooting value $112.31969$ quoted above is also a double-precision diagnostic.

\begin{table}[ht]
\centering\small
\caption{Negative-control audit for the Wong polynomial certificate. The same candidate-generation protocol is used at degree $28$, on $800$ cells, with fixed $\eta=3\times10^{-4}$; acceptance requires $R_{\rm cell}\ge\eta/2$ on every cell and positivity of $W$. For failed candidates, $R_{\rm cell,lo}$ is the exact-rational lower bound at the first failing cell; for accepted candidates it is the worst-cell lower bound. The final column is a double-precision diagnostic, not part of the certificate.}
\label{tab:wong-sharp}
\begin{tabular}{ccccc}
\toprule
$\beta$ & search result & $R_{\rm cell,lo}$ & $\eta/2$ & $T_*(G_0)/[2\,\delta H_t]$\\
\midrule
112.20 & no accepted candidate & $-5.336\times10^{-4}$ & $1.5\times10^{-4}$ & 0.994260\\
112.31 & no accepted candidate & $1.478\times10^{-4}$ & $1.5\times10^{-4}$ & 0.999407\\
112.32 & no accepted candidate & $1.466\times10^{-4}$ & $1.5\times10^{-4}$ & 1.000027\\
112.335 & accepted & $1.725\times10^{-4}$ & $1.5\times10^{-4}$ & 1.000911\\
112.34 & accepted & $1.739\times10^{-4}$ & $1.5\times10^{-4}$ & 1.001176\\
\bottomrule
\end{tabular}
\end{table}

\paragraph{Why the polynomial certificate excludes every admissible center.}
The implication from the cell inequalities to non-existence is pointwise and does not use monotonicity of the polynomial $W$. The certificate starts at a rational left endpoint $x_s$ and extends to $x_t$; the argument below explains why this single interval suffices to cover the entire admissible-center set. Let $x_s$ denote the rational left endpoint of the certificate interval (stored under the legacy name $x_0$ in the JSON records), and define $g_s=
u(x_s-x_f)$. Set $g=
u(x-x_f)$ and write
\begin{equation}
S(g)=2\bigl(W(x)-H_f\bigr),
\qquad
h(g,t)=\sqrt{\left[2D(g)+6H_ft+\frac32t^2\right]_+}.
\label{eq:wong-S-h}
\end{equation}
The normalization of the Wong potential and the definition of $R$ give the exact identities
\[
h(g,S)^2=2\bigl(V(x)+3W(x)^2\bigr),
\qquad
h(g,S)^2-S'(g)^2=2R(x)\geq\eta>0.
\]
Thus, $S'(g)\leq h(g,S(g))$. Since the certificate also proves $W>0$, one has $S>-2H_f$. On the comparison range $t\geq S$, the radicand is increasing in $t$, because its derivative is $6H_f+3t\geq6W>0$. The scalar comparison principle therefore applies. The analytic Taylor bound $D(g)\geq c g^2$ on $[0,g_s]$, where $c=\tfrac12D''(0)>0$ is the quadratic coefficient of $D$ at the origin, gives
\[
T_*(g_s)\geq\int_0^{g_s}\sqrt{2D(g)}\,\dd g
\geq\sqrt{c/2}\,g_s^2=:\tau_0.
\]
Since the exact start check is $S(g_s)\leq\tau_0$, and $S'\le h(g,S)$, the scalar comparison principle initialized at $g_s$ gives $S(g)\leq T_*(g)$ for every $g\in[g_s,g_0]$ up to any candidate center.

It remains to show that the certificate interval covers every admissible center, rather than only the particular center used to construct the polynomial. The factorization
\begin{equation}
V(x)-V_f=\frac{3\beta\varepsilon^2}{4}(x-x_f)^2 n(x),
\label{eq:wong-factor}
\end{equation}
where
\[
n(x)=x^2+\left(2x_f-\frac13\right)x+3x_f^2-\frac23x_f-2,
\]
shows that $V(x)<V_f$ is equivalent to $n(x)<0$ for $x>x_f$. The exact interval signs $n(x_s)>0>n(x_t)$ and $n'(x_s)<0<n'(x_t)$ place the first zero of $n$ strictly to the right of $x_s$ and show that $n<0$ from that zero through $x_t$. The ordering lemma already proved in Section~\ref{sec:general} excludes centers beyond $x_t$. Thus every admissible center lies in the certificate interval $x_s<x\leq x_t$.

At any such center $x$, let $H_0:=\sqrt{-V(x)/3}$ denote the AdS rate evaluated at the candidate center. Then $V(x)<V_f<0$ and $R(x)>0$ imply $3W(x)^2>-V(x)=3H_0^2$. Since $W>0$, this gives $S(g_0)>2\, \delta H$. But the comparison and Theorem~\ref{thm:selfcons} give
\[
2\, \delta H< S(g_0) \leq T_*(g_0) \leq\int_0^\infty\phi'^2\,\dd\xi <2\, \delta H,
\]
a contradiction. This completes the exclusion argument. In particular, the separately checked endpoint inequality $W(x_t)>H_t$ is a redundant consistency check, not the step that transfers the endpoint value to interior centers; no sign condition on $W_x$ is required.

\paragraph{Continuous-interval exclusion from the self-consistent test.}
A high-precision scan over the full admissible-center interval places the diagnostic all-center transition near
\[
\beta_{\rm sc,all}^{\rm diag}\simeq118.02603081.
\]
This decimal value remains a numerical diagnostic; it is not asserted to be the exact transition parameter. We have, however, certified a nontrivial interval above it. For this purpose, define the difference
\[
\mathcal G(\beta,\phi_0)=\mathcal B_{\rm sc}(\beta,\phi_0)-2\bigl(H_0(\beta,\phi_0)-H_f(\beta)\bigr).
\]
an exact-rational certificate gives, at the limiting center $\phi_0\to\phi_t$, $\mathcal B_{\rm sc}^{\rm lower}-[2\,\delta H_t]^{\rm upper}>4.01\times10^{-7}>0$.
A separate exact-rational monotonicity certificate proves that $\mathcal G(\beta,\phi_0)$ decreases with the center coordinate $\phi_0$ and increases with $\beta$ throughout the parameter band. Consequently, its minimum over the admissible-center interval and the parameter band is attained at the limiting center $\phi_0=\phi_t$ and at the lower parameter endpoint $\beta=118.0261$. Therefore,
\begin{equation}
\mathcal B_{\rm sc}(\phi_0)-2\,\delta H>0
\quad\text{for all }a<\phi_0\leq\phi_t,\quad
118.0261\leq\beta\leq118.1.
\label{eq:wong-band}
\end{equation}
The necessary condition of Theorem~\ref{thm:general-selfconsistent} is therefore violated for every admissible center throughout this interval, excluding regular nonconstant $O(4)$ bounces in the stated Wong benchmark there.

The proof uses the endpoint Taylor-neighborhood enclosure, rational Bernstein curvature bounds and a refined cumulative primitive enclosure, as implemented in \url{wong/beta1180261\_refined/certify\_wong\_beta\_interval\_1180261\_1181.py}. Let $A(x):=B(x)-B(x_f)$, so that the crossings of $V=V_f$ are the zeros of $A$; let $J$ denote the cumulative barrier primitive, $J_{\rm lower}$ its certified rational lower bound and $r_L$ a certified lower bound on the root of the frozen comparison radicand. The rational crossing bracket $[a_L,a_U]$ is checked by exact signs $A(a_L)>0>A(a_U)$ and a strict negative bound on $A'$ across the bracket. The inner lower integral is taken only up to $a_L$; the nonnegative contribution on $[a_L,a_U]$ is discarded. For every $x\geq a_U$, the cumulative primitive has saturated at the true crossing $a\in[a_L,a_U]$ and hence $J(x)=J(a)\geq J_{\rm lower}(a_L)$. Freezing the primitive at this certified lower value gives a pointwise lower comparison radicand on $[a_U,r_L]$. Its square root is proved positive and concave, so the composite trapezoid gives a rigorous lower bound; the remaining nonnegative contribution beyond $r_L$ is discarded. The scripts and exact run outputs are included in the supplementary archive. The interval does not establish the exact transition, nor does it imply existence below $\beta=118.0261$.

\paragraph{Comparison with the numerical Boucher and shooting thresholds.}
The certified lower endpoint $118.0261$ is about $5.1\%$ above the direct-shooting/Boucher breakdown value $112.31969$, and about $5.0\%$ above the $112.4$ value quoted by Wong et al. Thus, the explicit integral bound improves the plain barrier-only threshold (about $178.6$ in a double-precision scan), but does not reach the numerically inferred Boucher-branch breakdown threshold. The two independent double-precision diagnostics, namely the Boucher initial-value integration and direct shooting of the full CdL equations, both give approximately $112.31969$. These estimates are not interval-certified.

Near that limiting value, the bounce spends a long interval near the true vacuum at large $\rho$, so the $1/\rho^2$ correction becomes small, consistent with the PA picture. The discrepancy with Wong's rounded value $112.4$ remains at the level of their reported shooting precision.

As an additional fixed-parameter check, at the exact rational parameter value $\beta=120$, an exact-rational Bernstein certificate proves an all-center violation with the uniform margin
\[
\mathcal B_{\rm sc}(\phi_0)-2\,\delta H\geq0.04474874691880644472
\qquad (a<\phi_0\leq\phi_t).
\]
This independent certificate is generated by \url{wong/certify\_wong\_beta120.py}.

\section{Generalizations}\label{sec:general2}
This section sketches the extension of the single-field 4D results to higher spacetime dimension and to multiple scalar fields, and states what is not covered. Neither extension is developed into a full proof here.

\paragraph{Spacetime dimension.}
For $O(d)$-symmetric solutions,
\[
ds^2=\dd\xi^2+\rho^2\dd\Omega_{d-1}^2,
\qquad d\geq3,
\qquad \kappa=1,
\]
the constraint reads $f^2=\rho^{-2}+H^2$, where now
\[
H^2=\frac{2E}{(d-1)(d-2)},
\qquad
E=\frac12\phi'^2-V,
\qquad
H_f=\sqrt{\frac{-2V_f}{(d-1)(d-2)}},
\]
and the radial identities generalize to $E'=-(d-1)f\phi'^2$ and $H'=-f\phi'^2/[(d-2)H]$. Since $f^2=H^2+\rho^{-2}$ gives $f/H>1$, integrating $H'$ from the regular center to the asymptotically $\AdS_d$ end yields
\[
\int_0^\infty\phi'^2\,\dd\xi
<(d-2)(H_0-H_f),
\qquad
H_0=\sqrt{\frac{-2V(\phi_0)}{(d-1)(d-2)}}.
\]
The potential barrier $B_f(\phi_0)$ of equation \eqref{eq:Bf} is unchanged, because it is purely a field-space quantity. The proof of Theorem~\ref{thm:general} therefore carries over with the replacements noted above, giving the necessary condition
\begin{equation}
B_f(\phi_0)<(d-2)(H_0-H_f).
\label{eq:ddim-criterion}
\end{equation}
\footnote{where, for $d=4$, the budget reduces to $2\,\delta H$ as defined in \eqref{eq:deltaH-def}.} Similarly, the tail-action estimate becomes $H-H_f\geq Q/(d-2)$ with $Q(\xi)=\int_\xi^\infty\phi'^2\,\dd\xi$, and the pointwise radicand of equation \eqref{eq:Wsc} is replaced by
\begin{equation}
2(V-V_f)+2(d-1)H_fB_f
+\frac{d-1}{d-2}B_f^2.
\label{eq:ddim-radicand}
\end{equation}
For $d=4$, these expressions reduce to those of Section~\ref{sec:general}: the bound becomes $B_f(\phi_0)<2\,\delta H$ with $H_0=\sqrt{-V(\phi_0)/3}$, and the radicand becomes $2(V-V_f)+6H_fB_f+\frac32B_f^2$. No monotonicity assumption is needed at any $d$, because the proof of Theorem~\ref{thm:general} does not use one.

\paragraph{Several fields.}
Working in four dimensions for simplicity, consider $N$ scalar fields with a flat target-space metric. The same energy identities hold after replacing $ \phi'^2$ by $|\boldsymbol\phi'|^2$ and taking $E=\frac12|\boldsymbol\phi'|^2-V(\boldsymbol\phi)$. In particular, the pointwise energy inequality gives $|\boldsymbol\phi'|^2\geq2[V(\boldsymbol\phi)-V_f]_+$. Let $\gamma$ denote the trajectory traced by $\boldsymbol\phi(\xi)$ in field space. By the area formula,
\[
\begin{aligned}
\int_0^\infty|\boldsymbol\phi'|^2\,\dd\xi
&=
\int_\gamma|\boldsymbol\phi'|\,|\dd\boldsymbol\phi|\\
&\geq
\int_\gamma
\sqrt{2[V(\boldsymbol\phi)-V_f]_+}\,
|\dd\boldsymbol\phi| \geq
d_J(\boldsymbol\phi_0,\boldsymbol\phi_f),
\end{aligned}
\]
where $d_J$ is the geodesic distance in the Jacobi--Agmon metric
\[
\dd s_J=
\sqrt{2[V(\boldsymbol\phi)-V_f]_+}\,
|\dd\boldsymbol\phi|.
\]
The last inequality holds because the length of the actual trajectory $\gamma$ cannot be smaller than the geodesic distance obtained by minimizing over all connecting paths. Combining this with the energy-dissipation bound gives
\begin{equation}
d_J(\boldsymbol\phi_0,\boldsymbol\phi_f)
<2\,\delta H
\label{eq:multifield-criterion}
\end{equation}
for every regular bounce, with $H_0=\sqrt{-V(\boldsymbol\phi_0)/3}$. The analog of Lemma~\ref{lem:ordering} is that $V(\boldsymbol\phi(\xi))>V(\boldsymbol\phi_0)$ for all $\xi>0$, which follows from the same energy identity and does not require the trajectory to be straight or monotone in any individual field component. Thus, the necessary condition is a statement about the center point $\boldsymbol\phi_0\in\{V<V_f\}$; to prove non-existence, it suffices to verify $d_J\ge2\,\delta H$ on all of $\{V<V_f\}$. The dimensional generalization above and the multi-field generalization here combine in the obvious way. The multi-field case is only sketched here, and a detailed proof is not attempted.

\paragraph{What is not covered.}
Minkowski false vacua ($H_f=0$) lose the strictly positive lower bound $f>H_f>0$ on the friction used in Lemma~\ref{lem:phiprime} and in Theorem~\ref{thm:general-selfconsistent}; when $H_f=0$, this uniform positive bound is lost (for the Minkowski case, see the appendix of \cite{MPW2017}). De~Sitter bounces are also outside the present analysis, since their Euclidean geometries are compact rather than having the noncompact asymptotically AdS end assumed here. Non-$O(4)$ configurations and singular solutions lie outside the class of solutions addressed by the theorems. Finally, we do not prescribe a holographic boundary condition at the AdS end beyond the asymptotic assumptions stated in Section~\ref{sec:setup}.

\section{Discussion and limitations}\label{sec:discussion}

\paragraph{Summary of results.}
The physical inputs of this paper are not new: the energy-dissipation inequality is due to Masoumi, Paban and Weinberg, the TW limit to
Coleman and de Luccia, Parke, and Abbott and Park, the fake-superpotential criterion to Boucher and Espinosa, and the related discussion of converse and sharpness questions to Park and Abbott. What is new is the explicit potential-only packaging, the two self-consistent refinements (the explicit $\mathcal B_{\rm sc}$ test of Theorem~\ref{thm:general-selfconsistent} and the implicit $T_*$ refinement of Theorem~\ref{thm:selfcons}), the first-passage weighted tests of Section~\ref{sec:weighted}, and the exact-rational and interval certification of these tests on named examples.

\paragraph{Key features.}
With that understood, the basic theorem provides an obstruction that is independent of the detailed radial profile. Its most useful feature is the separation between a potential-only field-space cost and a gravitational budget. For the quartic reference potential, the separation is large and interval-certified, giving a robust non-existence result. For the sextic families, the basic condition is satisfied by the published examples and therefore does not exclude them; the non-monotone self-consistent strengthening is certified for all 16 sextic examples and yields a stronger lower bound on the field-space cost than the basic barrier estimate. On the Wong quartic family, it now rigorously excludes all admissible centers for $118.0261\le\beta\le118.1$, still above the direct-shooting vanishing point near $\beta\simeq112.32$ (Section~\ref{sec:benchmark}); the value $\beta_*=112.4$ quoted by Wong et al.\ is close to the direct-shooting value, with the difference comparable to the precision at which their threshold is reported. The degree-twelve examples show that the potential-side ingredients of a first-passage weighted refinement can be certified, over the rounding boxes of the source table as well and that the resulting weighted necessary condition does not exclude any of the four samples, without requiring global profile monotonicity. The plain, weighted and self-consistent integral conditions are necessary tests and are logically distinct from the fake-superpotential initial-value criterion; no universal ordering between the two families of criteria is asserted.

\paragraph{Several limitations.}
Several limitations should be kept explicit. (i) The general inequality is necessary, not sufficient. (ii) The strengthened weighted condition requires a definite sign of $V'$ on the field interval between the center and the asymptotic extremum; it then controls only the first-passage segment, not the later radial trajectory. (iii) The sextic interval certificates apply to the displayed decimal inputs interpreted as exact rationals and do not provide error bars for the underlying unrounded shooting data. (iv) Our analysis concerns regular single-field $O(4)$-symmetric solutions with the specified asymptotically $\AdS_4$ end; it does not address non-$O(4)$ configurations (in flat space, the nontrivial solution of lowest action is $O(4)$-symmetric \cite{ColemanGlaserMartin1978}, but that argument does not include gravity; Coleman and de Luccia note that there is no corresponding theorem for the gravitational bounce \cite{CDL1980}, as repeated in \cite{DunneWang2006}), singular solutions or different boundary conditions, and the multi-field statement of Section~\ref{sec:general2} is only sketched. (v) All exact computational certificates are statements about the rationalized decimal inputs explicitly listed in the paper or its computational supplement. The degree-twelve certificates apply to the displayed decimals, while robustness to the rounding of the source table is covered by the separate interval box certificate of Section~\ref{sec:degree12}. The new sextic self-consistent certificate applies to the displayed exact-decimal centers and does not cover parameter-rounding boxes. The independent audit scripts \url{diagnostics/audit/audit\_quartic\_mpmath.py}, \url{diagnostics/audit/audit\_sextic\_selfconsistent.py} and \url{diagnostics/audit/audit\_degree12\_budget\_mp.py} re-derive the
quartic quantities at 40 digits, the sextic generalized self-consistent bounds and the degree-twelve budgets, respectively. These audits should be distinguished from the interval and exact-rational certificates. None of the three audit scripts provides interval-arithmetic or exact-rational guarantees, and their numerical precision and arithmetic assurances are not interchangeable with those of the certified computations. None of these checks converts the necessary tests into existence proofs. The double-precision shooting and quadrature calculations are diagnostic only and are not used as rigorous certificates.

\paragraph{How binding is the criterion on the sextic families?}
Let $R=\sigma/[4\,\delta H_t]$ denote the ratio of the barrier cost to the largest budget over $(a,\varphi_t)$. Since the actual budget is smaller than this limiting budget for every interior center, the basic theorem excludes every center in $(a,\varphi_t)$ whenever $R\ge1$. A double-precision scan (diagnostic only) reproduces the values of $\sigma$ in Table~\ref{tab:sextic} and gives, for potentials bounded below ($c_6>0$, Remark~\ref{rem:Cf}), $R<1$ throughout the explored range, e.g.\ $R=0.63$ ($\Delta=30.1,\varphi_t=1$), $0.71$ ($30.1,0.25$), $0.89$ ($100,0.25$) and $0.97$ ($1000,0.25$) at $v_0$ just above the boundedness threshold $v_0^*=\Delta^2\varphi_t^4/1536$. Thus, in this deformation family, the plain criterion is not binding at the explored
parameters. The approach $R\to1$ as $\Delta\to\infty$ is indicated by this scan and is not certified. For Theorem~\ref{thm:general-selfconsistent}, the 16 published benchmark samples have the certified ratios stated in Section~\ref{sec:sextic}; the field-rescaling factors in Table~\ref{tab:sextic-rescaling} use the separate one-sided $T_*$ refinement and are not asserted for $\mathcal B_{\rm sc}$ itself. Violations $R>1$ do occur for sufficiently negative $v_0$ (e.g.\ $\Delta=30.1$, $\varphi_t=1$, $v_0\lesssim-30$), but there $c_6<0$, the candidate set $\Ccal$ extends to far-away centers where the condition is satisfied, and no non-existence statement follows. We stress that these scans are not certified.

\paragraph{Cross-check with the fake-superpotential criterion.}
As an independent numerical check, we integrated the Boucher equation $V=8W_\varphi^2-6W^2$ in the Ghosh normalization, with $W(\varphi_f)=H_f$, from the AdS extremum along both branches of $W''(\varphi_f)$. For each branch, we recorded the first field value encountered along the direction of integration at which $V+6W^2$ vanishes. For the quartic potential of Section~\ref{sec:quartic},
the branch with $W''>0$ continues without breakdown past the true minimum $\phi_t$ (checked up to $\phi=1.15$), which is consistent with the absence of a bounce proved above; the other branch breaks down at $\phi\simeq0.167$, close to the barrier top. For Family~I with $v_0=1$, the branches break down at $\varphi_s=0.95$ ($W''>0$) and $\varphi_s=0.67$ ($W''<0$), and for Family~I with $v_0=20$, at $\varphi_s=0.62$ ($W''>0$) and $\varphi_s=0.40$ ($W''<0$); for Family~III with $v_0=0.05$, the two breakdowns occur at
$\varphi_s=0.24$ and $\varphi_s=0.17$. In each case, the numerical breakdown precedes the reported center. These are double-precision branch diagnostics, not certified results. In particular, branch breakdown does not prove the existence of a bounce and the calculations do not establish the PA converse. The fake-superpotential inequality supplies a separate sufficient non-existence test when an admissible real function satisfying it can be constructed; no universal ordering between that test and the potential-integral necessary conditions is asserted here.

For the quartic potential of Section~\ref{sec:quartic}, a degree-twelve polynomial $P$ satisfying the inequality $V\geq2P'^2-3P^2$ 
on $[-3,3]$ was found numerically, but its validity over the full interval was not certified. This numerical candidate is consistent with the exclusion proved there, but is not used as part of its proof. For the family of Section~\ref{sec:benchmark}, the dS local condition $|V''(\phi_{\rm top})|>4H^2$ is automatically satisfied because $\beta\gtrsim105\gg4$ in the Wong normalization, and therefore carries no information.

\paragraph{Outlook.}
A natural next question is whether weighted identities can be sharpened without imposing global monotonicity. Formally, multiplication of the scalar equation by a test function $g(\phi)$ gives
\begin{equation}
\left[\rho^3g(\phi)\phi'\right]_{0}^{\infty}
=\int_0^\infty\rho^3
\left[g'(\phi)\phi'^2+g(\phi)V'(\phi)\right]\,\dd\xi.
\label{eq:weighted-identity}
\end{equation}
At the regular center, $\rho(0)=0$ and $\phi'(0)=0$, so the lower boundary contribution $\rho^3g(\phi)\phi'$ vanishes. At the asymptotic AdS end, however, the upper contribution vanishes only if the scalar falloff is sufficiently fast for the chosen test function $g$; only then does the identity reduce to the zero-integral relation. Such falloff is not part of our minimal hypotheses in Section~\ref{sec:setup}; any use of this identity in a future non-monotone estimate must therefore state and verify the
additional boundary condition. Even when valid, the two terms generally have competing signs. We do not claim a further weighted estimate for trajectories whose potential derivative changes sign between the center and the asymptotic extremum.

\section{Conclusions}\label{sec:conclusion}
We have formulated, strengthened and certified potential-only necessary conditions for regular $O(4)$ Euclidean bounces approaching an AdS extremum (minimum or maximum), building on the energy-dissipation inequality of \cite{MPW2017}. The basic and weighted integral tests are logically distinct from the fake-superpotential criterion: each can certify non-existence when it fails, but no universal ordering between them is asserted here. The explicit $\mathcal B_{\rm sc}$ and implicit $T_*$ refinements strengthen the basic barrier integral; the implicit $T_*$ refinement is related to the Boucher~\cite{Boucher1984} equation but is not presented as a proof of the Park–Abbott converse. The quartic model is excluded by a strict interval-certified mismatch between barrier cost and gravitational allowance, and independently by a degree-26 inequality-form Boucher certificate. All 16 sextic samples across the three families of Ghosh et al. \cite{Ghosh2021} satisfy the basic and non-monotone self-consistent necessary tests, in agreement with the bounces reported there; passing these tests is consistent with, but does not independently establish, those solutions. For four degree-twelve examples, an exact Bernstein certificate proves the required sign of the potential derivative; the field equation then guarantees monotonicity up to the first arrival at the asymptotic extremum, and a rational upper-bound calculation shows that the resulting first-passage weighted obstruction, in both the original and the sharper $\coth$-weighted form, is not triggered, even over the rounding boxes of the source table. These tests therefore do not exclude the four degree-twelve samples; this is not an existence result. The non-monotone self-consistent strengthening is certified in exact rational arithmetic for the 16 sextic examples, and an exact-rational rescaling argument gives sufficient all-center quenching factors for the 14 bounded-below sextic samples. The limitations of the method in the remaining regimes---the two unbounded-below sextic samples, the Wong et al. \cite{Existence2017} quartic family (where the certified band lies above the numerically inferred direct-shooting vanishing point), and the degree-twelve local-maximum examples---are made explicit in the corresponding sections. The combined results demonstrate a useful but deliberately limited strategy: a violated necessary condition proves non-existence, whereas a satisfied one leaves the existence question open.

Table~\ref{tab:status} collects the principal quantitative claims of the paper and states whether each is certified, diagnostic or a protocol audit, together with the record that supports it. The distinction is the one maintained throughout: a certified entry is an exact-rational or outward-rounded interval statement about explicitly listed rational inputs; a diagnostic entry is a double-precision computation that motivates but does not prove anything; and a protocol-audit entry assesses the specified candidate-search procedure itself, so that failure to find an accepted candidate is not a proof that no such certificate exists.

\begin{table}[p]
\centering\small
\caption{Logical status of the quantitative results. Entries are classified as certified, diagnostic or protocol-audit-only. Certified entries are exact-rational or outward-rounded interval statements about the rationalized decimal inputs listed in the paper or its supplement. Diagnostic entries are double-precision computations and are not used in any proof. Protocol-audit entries assess the specified polynomial-candidate search procedure; failure to find an accepted candidate is not a proof that no such certificate exists.}\label{tab:status}
\setlength{\tabcolsep}{3pt}
\begin{tabular}{@{}>{\raggedright\arraybackslash}p{5.0cm}>{\raggedright\arraybackslash}p{4.4cm}>{\raggedright\arraybackslash}p{1.5cm}>{\raggedright\arraybackslash}p{4.2cm}@{}}
\toprule
Result & Method & Status & Record\\
\midrule
Quartic: all-center exclusion,
$\sigma_-/2\,\delta H_t=11.556$
& outward-rounded interval arithmetic on the exact factorization
& certified
& \texttt{quartic/}, independent interval\\
Quartic: independent exclusion
& degree-26 inequality-form Boucher function, 800 rational cells
& certified
& \texttt{quartic/}, Boucher certificate\\
Sextic: 16 samples satisfy $\mathcal B_{\rm sc}<\text{budget}$
& exact Sturm isolation, Bernstein bounds, rational square roots
& certified
& \texttt{sextic/}, self-consistent certificate\\
Sextic: field-stretching factors, Table~\ref{tab:sextic-rescaling}
& exact-rational monotone Euler bound, 8000 cells
& certified
& \texttt{sextic/}, field-rescaling thresholds\\
Degree-twelve: four samples are not excluded by the weighted tests,
including over the rounding box
& exact Bernstein and rational cell bounds
& certified
& \texttt{degree12/}, box certificate\\
Wong: nine fixed $\beta$ from $112.33$ to $200$
& rational polynomial subsolution, 800 cells per value
& certified
& \texttt{wong/}, fixed-$\beta$ certificates\\
Wong: $118.0261\le\beta\le118.1$, all centers
& exact-rational monotonicity and Bernstein bounds
& certified
& \texttt{wong/}, refined band\\
Wong: $\beta=120$, uniform margin $0.0447$
& exact Bernstein certificate
& certified
& \texttt{wong/}, $\beta=120$ certificate\\
Wong: negative-control search, Table~\ref{tab:wong-sharp}
& rational degree-28, 800-cell margin test
& protocol audit only
& Table~\ref{tab:wong-sharp}\\
\midrule
Wong: $\sigma/2\,\delta H_t$ at eight values of $\beta$
& double-precision Simpson quadrature
& diagnostic
& Section~\ref{sec:benchmark}\\
Wong: crossing of the criterion at $\beta=112.3197$;
direct shooting at $112.31969$
& double-precision ODE integration and shooting
& diagnostic
& Section~\ref{sec:benchmark}\\
Quartic: self-consistent ratios $43.6$, $56$, $50$
& double-precision quadrature
& diagnostic
& \texttt{quartic/}, self-consistent diagnostic\\
Wong: plain barrier threshold $\simeq178.6$
& double-precision parameter scan
& diagnostic
& Section~\ref{sec:benchmark}\\
\bottomrule
\end{tabular}
\end{table}

\subsection*{Computational reproducibility}
The accompanying computational archive contains the source files used for the calculations in this paper, exact rational input records, reference outputs and execution logs. The proof-producing routines are separated from double-precision scans and shooting calculations, which are retained as diagnostics and are not used as rigorous certificates. The archive README gives the software requirements and run commands, and the claim-to-code map links each principal calculation to its source script and output records. 

The supplied scripts and execution records establish the sextic Sturm/root-order, interval-barrier, 16-sample generalized self-consistent
and 14-sample field-rescaling certificates; the quartic degree-26 inequality-form Boucher certificate and two independent interval checks; the Wong $\beta=120$ all-center and continuous-$\beta$ interval certificates; the degree-twelve exact sign/algebraic checks and rounding-box certificate; and the exact-rational Wong implication audit. The sextic self-consistent certificate establishes
$\mathcal B_{\rm sc}^{\rm upper}<\mathrm{budget}^{\rm lower}$ for all 16 samples, with smallest gap $0.027284737173278023$. The degree-twelve rounding-box certificate covers four samples, with 32 parameter sub-boxes and 300 field-space cells per sub-box; all four certified upper ratios are below one. For the nine fixed-$\beta$ Wong certificates, the stored rational polynomial coefficients were rechecked with exact-integer arithmetic on all 800 cells per record (7200 cell checks total), including the start and endpoint checks. These are nine discrete fixed-parameter exclusions and do not imply exclusion on the intervals between them. The separate continuous-$\beta$ certificate covers only $118.0261\leq\beta\leq118.1$, and the $\beta=120$ all-center certificate is a separate result.

The 2000-cell $U$ and $\mathcal B_{\rm mon}$ enclosures are supplied with their execution records. The corresponding 2000-cell $\mathcal B_{\coth}$ calculation is documented by the complete successful log \url{RUN\_degree12-core.log}; an additional successful reproduction is recorded in the independent-verification log supplied with the handoff package.

The optional numerical reconstruction of the Wong polynomial candidates is not required to verify the stored certificates: the rational candidates are checked by \url{AUDIT\_RUN\_LOGS/wong\_fullcell\_integer\_exact.py}, which verifies all 7200 cells. The added negative-control audit is generated by \url{wong/wong\_negative\_control.py}; its failure rows are protocol diagnostics only, while the two accepted candidates are independently checked by the same exact-integer verifier. The quartic and Wong figures are
supplied with their source scripts in the handoff archive; the plotted Wong curves remain double-precision diagnostics. The canonical sextic self-consistent script is \url{sextic/certify\_generalized\_sextic.py}. The field-rescaling factors are generated by \url{sextic/field\_rescaling\_thresholds.py} and independently cross-checked between 4000 and 8000 rational cells by \url{sextic/audit\_field\_rescaling\_thresholds.py}. The latter certificate proves that every stretching factor strictly above the table
values in Table~\ref{tab:sextic-rescaling} excludes all admissible centers of the stretched potential; it is not a no-bounce statement for the original unscaled potentials.

The non-canonical script \url{archive/noncanonical/sextic\_selfconsistent\_certificate.py} is retained only for transparency; because it compares two lower bounds, it is not used as a pass certificate. The degree-twelve rational certificates apply to the displayed decimal inputs, while the separate rounding-box calculation treats the six source-table entries independently. All rational certificates apply to the rationalized decimal inputs supplied with the archive. The double-precision shooting and scans remain diagnostics, not rigorous proofs.


\section*{Declaration of the Use of AI Tools}
Generative AI tools including ChatGPT (GPT-6), Claude (Sonnet 5.5), Qwen (4-Max) and Perplexity Computer were used to assist in writing the manuscript and in checking analytical and numerical calculations. All calculations and results are verified by the author.

\section*{Data availability}
The scripts and their logs are supplied as supplementary files. No external experimental dataset was generated or analysed.

\begin{appendices}
\section{\large{Detailed proof of the one-sided last-passage theorem}}
\label{app:last-passage}

For completeness, we record the comparison steps in the proof of Theorem~\ref{thm:selfcons} in detail, in the notation of that theorem,
recalling the auxiliary quantities $Q(\xi)$, $h(g,t)$, $\xi_u$, $\Lambda(u)$, $L(g)$ and $G_0$. The argument uses only the radial identities of Section~\ref{sec:setup} and the energy-dissipation bound \eqref{eq:uppergrad}. We first treat the case $\phi_0>\phi_f$; the case $\phi_0<\phi_f$ is handled by reflection at the end. Write
\[
G_0=\phi_0-\phi_f,\qquad
D(g)=V(\phi_f+g)-V_f,\qquad
h(g,t)=\sqrt{\left[2D(g)+6H_ft+\tfrac32t^2\right]_+},
\]
for $g,t\geq0$. Since $D$ is continuous, $h$ is continuous and nondecreasing in its second argument.

\paragraph{Tail estimate.}
Define $Q(\xi)=\int_\xi^\infty\phi'(s)^2\,\dd s$. Integrating $H'=-f\phi'^2/(2H)$ from $\xi$ to infinity, together with $f/H\geq1$, gives
\[
H(\xi)-H_f=\frac12\int_\xi^\infty\frac{f}{H}\phi'^2\,\dd s
\geq\frac12Q(\xi).
\]
Using $\phi'^2=2(V+3H^2)$ and $3H_f^2=-V_f$, we obtain
\[
\begin{aligned}
\phi'(\xi)^2
&=2\bigl(V(\phi(\xi))-V_f\bigr)+6\bigl(H(\xi)^2-H_f^2\bigr)\\
&\geq2\bigl(V(\phi(\xi))-V_f\bigr)+6H_fQ(\xi)+\tfrac32Q(\xi)^2,
\end{aligned}
\]
where the second line uses $H\geq H_f+Q/2$, hence $H^2-H_f^2\geq H_fQ+Q^2/4$. Moreover, the energy bound \eqref{eq:uppergrad} gives $0\leq Q(\xi)\leq Q(0)<2\,\delta H<\infty$, so the tail integral is finite.

\paragraph{Last-passage map.}
For each $u\in(\phi_f,\phi_0)$, consider the level set $\mathcal S_u=\{\xi\geq0:\phi(\xi)=u\}$. This set is nonempty by continuity, since $\phi(0)=\phi_0>u$ and $\phi(\xi)\to\phi_f<u$ as $\xi\to\infty$. It is closed, and it is bounded because the asymptotic convergence to $\phi_f$ prevents $\phi$ from attaining $u$ at sufficiently large $\xi$. Hence, it has a maximum, which we denote by
$\xi_u=\max\{\xi\geq0:\phi(\xi)=u\}$. If $u_1<u_2$, the last passage through $u_2$ occurs no later than the last passage through $u_1$: after $\xi_{u_1}$, the field satisfies $\phi<u_1<u_2$ forever, so $\xi_{u_2}\leq\xi_{u_1}$. Define $\Lambda(u)=Q(\xi_u)$. Since $Q$ is nonincreasing in $\xi$ and $\xi_u$ is nonincreasing in $u$, the function $\Lambda$ is nondecreasing in $u$. This construction does not require the scalar profile $\phi(\xi)$ to be monotone and does not require finite total variation; it only uses the last visit to each field value.

\paragraph{Area-formula comparison.}
Let $\phi_f<u_1<u_2<\phi_0$. On the interval $[\xi_{u_2},\xi_{u_1}]$, every intermediate value $v\in(u_1,u_2)$ is attained. The 1D area formula, applied to the $C^1$ map $\xi\mapsto\phi(\xi)$ on this interval, gives
\[
\int_{\xi_{u_2}}^{\xi_{u_1}}\phi'(\xi)^2\,\dd\xi
=
\int_{\mathbb R}
\left(\sum_{\substack{\xi\in[\xi_{u_2},\xi_{u_1}]\\ \phi(\xi)=v}}
|\phi'(\xi)|\right)\dd v.
\]
For each $v\in(u_1,u_2)$, the last-passage point $\xi_v$ lies in $[\xi_{u_2},\xi_{u_1}]$ and is one of the preimages in the sum. Keeping only this contribution and applying the pointwise tail estimate at $\xi_v$, where $\phi(\xi_v)=v$ and $Q(\xi_v)=\Lambda(v)$, yields
\[
\begin{aligned}
\Lambda(u_2)-\Lambda(u_1)
&=Q(\xi_{u_2})-Q(\xi_{u_1})
=\int_{\xi_{u_2}}^{\xi_{u_1}}\phi'(\xi)^2\,\dd\xi\\
&\geq\int_{u_1}^{u_2}|\phi'(\xi_v)|\,\dd v
\geq\int_{u_1}^{u_2}h(v-\phi_f,\Lambda(v))\,\dd v\\
&\geq\int_{u_1}^{u_2}h(v-\phi_f,\Lambda(u_1))\,\dd v,
\end{aligned}
\]
where the last step uses $\Lambda(v)\geq\Lambda(u_1)$ for $v\geq u_1$ and the monotonicity of $h$ in its second argument. Critical values of $\phi$ (where $\phi'=0$) do not affect the inequality: the area formula holds for $C^1$ maps, and preimages with $\phi'=0$ contribute zero to the sum.

\paragraph{Passage to the integral inequality.}
Set $L(g)=\Lambda(\phi_f+g)$ for $0<g<G_0$. Fix $g\in(0,G_0)$ and choose $0<\delta<g$. For a partition $\delta=g_0<g_1<\cdots<g_N=g$, summing the two-point estimate over the cells gives
\[
L(g)-L(\delta)
\geq
\sum_{j=0}^{N-1}\int_{g_j}^{g_{j+1}}h(s,L(g_j))\,\dd s.
\]
As the mesh of the partition tends to zero, the left-endpoint step functions $s\mapsto L(g_j)$ converge to $L(s)$ at every continuity point of $L$. A monotone function has at most countably many discontinuities, so this convergence holds almost everywhere. Since $0\leq L(s)\leq Q(0)$ and $h$ is continuous, the integrands are uniformly bounded on the compact interval $[\delta,g]$. Dominated convergence therefore gives
\[
L(g)-L(\delta)\geq\int_\delta^g h(s,L(s))\,\dd s.
\]
Letting $\delta\downarrow0$ and using $L(\delta)\geq0$ yields
\[
L(g)\geq\int_0^g h(s,L(s))\,\dd s,
\qquad 0<g<G_0.
\]
This argument does not assume $L(0+)=0$; it uses only nonnegativity and monotonicity of $L$, and so it also covers the possibility that $L$ has a nonzero right limit or jump discontinuities.

\paragraph{Minimal Picard solution.}
Starting from $T_0(g)=0$, define the Picard iterates
\[
T_{n+1}(g)=\int_0^g h(s,T_n(s))\,\dd s,\qquad n=0,1,2,\ldots.
\]
Since $h$ is nonnegative, $T_1\geq T_0=0$, and because $h$ is nondecreasing in its second argument, induction gives $T_{n+1}\geq T_n$ for every $n$. Because $D$ is continuous on $[0,G_0]$, the function $h$ has at most linear growth in its second argument: on $[0,G_0]$, there is a constant $C>0$ with $h(g,t)\leq C(1+t)$ for $t\geq0$. The function $Y(g)=e^{Cg}-1$ is then an integral supersolution, since
\[
Y(g)=\int_0^g C(1+Y(s))\,\dd s\geq\int_0^g h(s,Y(s))\,\dd s,
\]
and induction gives $0\leq T_n\leq Y$ for every $n$. Hence, the Picard sequence has a finite pointwise limit $T_*(g)=\lim_{n\to\infty}T_n(g)$. By monotone convergence, $T_*(g)=\int_0^g h(s,T_*(s))\,\dd s$, so $T_*$
solves the integral equation; the integral equation also implies continuity of $T_*$. Since $T_0=0\leq L$ and $h$ is nondecreasing, induction using the integral inequality for $L$ gives $T_n\leq L$ for every $n$ and therefore $T_*\leq L$. Moreover, $T_*$ is the minimal nonnegative solution: any other nonnegative solution $U$ of the integral equation satisfies $U\geq T_0=0$ and, inductively, $U\geq T_n$ for every $n$, hence $U\geq T_*$.

Finally, because $Q$ is nonincreasing and $\xi_u\geq0$, we have
\[
Q(0)\geq Q(\xi_u)=\Lambda(u)\geq T_*(u-\phi_f),
\qquad \phi_f<u<\phi_0,
\]
where the last inequality uses $T_*\leq L$. Letting $u\uparrow\phi_0$ and using continuity of $T_*$ gives $Q(0)\geq T_*(G_0)$. Combining this with the strict energy bound
\[
Q(0)=\int_0^\infty\phi'^2\,\dd\xi<2\,\delta H
\]
proves the one-sided last-passage inequality \eqref{eq:selfconscrit}.

\paragraph{Reflection.}
If $\phi_0<\phi_f$, introduce the reflected field and potential $\widetilde\phi=-\phi$ and $\widetilde V(\widetilde\phi)=V(-\widetilde\phi)$. The reflected solution satisfies $\widetilde\phi_0>\widetilde\phi_f$, with $\widetilde\phi_f=-\phi_f$ as its asymptotic extremum, so the preceding argument applies directly to it with the one-sided potential
$\widetilde D(g)=\widetilde V(\widetilde\phi_f+g)-\widetilde V_f =V(\phi_f-g)-V_f$. The radial identities, the tail estimate and the
area-formula comparison are unchanged under this reflection, which proves the corresponding one-sided inequality for $\phi_0<\phi_f$.

\end{appendices}

\end{document}